\documentclass[12pt]{article}

\usepackage{draft}
\usepackage{putex}
\usepackage{amsmath, amssymb}
\usepackage{bbm}
\usepackage{graphicx}
\usepackage{caption}
\usepackage{subcaption}
\usepackage{xcolor}
\usepackage{tikz} 
\usepackage{tikz-feynman} 
\tikzfeynmanset{compat=1.1.0}
\numberwithin{equation}{section}
\numberwithin{table}{section}
\numberwithin{figure}{section}
\usepackage{multirow}
\usepackage{booktabs}
\usepackage{makecell}
\usepackage{pifont}
\tikzfeynmanset{compat=1.1.0}
\usepackage[colorlinks=true, linkcolor=blue, citecolor=blue, urlcolor=blue,linktoc=page]{hyperref}
\usepackage{braket}
\usepackage{cancel}
\usepackage{bbold}
\usepackage{comment}
\usepackage{dirtytalk}
\usepackage{mathtools}
\usepackage{setspace}
\usepackage{simpler-wick}
\usepackage{bbm}
\usepackage{perpage} 

\usepackage{todonotes}

\usepackage{chngcntr}
\newcommand{\as}{\alpha'}

\usepackage{cite}
\usepackage{framed}
\definecolor{shadecolor}{rgb}{0.95,0.95,0.97}
\definecolor{refkey}{rgb}{0.5,0.5,0}
\definecolor{labelkey}{rgb}{0.5,0.5,0}
\definecolor{citekey}{rgb}{0.5,0.5,0}
\definecolor{darkgreen}{rgb}{0,0.5,0}
\definecolor{darkblue}{cmyk}{0.9,0.9,0,0}
\definecolor{darkred}{rgb}{0.6,0,0.3}

\renewcommand{\Im}{{\rm Im}}

\def\eqref#1{(\ref{#1})}

\def\ket#1{|#1\rangle}
\def\bra#1{\langle #1 |}
\def\braket#1{\langle #1\rangle}

\newcommand{\pa}{\partial}

\def\bZ {\mathbb{Z}}

\def\bC {\mathbb{C}}

\def\be{\begin{equation}}
\def\ee{\end{equation}}
\def\ie{\begin{equation}\begin{aligned}}
\def\fe{\end{aligned}\end{equation}}
\def\ieg{\begin{equation}\begin{gathered}}
\def\feg{\end{gathered}\end{equation}}

\newcommand{\beq}{\begin{equation}}
\newcommand{\eeq}{\end{equation}}

\def\nullify#1{}

\usetikzlibrary{decorations.pathmorphing}
\makeatletter
\def\section{\@startsection {section}{1}{\z@}{-3.5ex plus -1ex minus 
		-.2ex}{2.3ex plus .2ex}{\large\bf}}
\makeatother
\makeatletter
\def\subsection{\@startsection {subsection}{1}{\z@}{-3.5ex plus -1ex minus 
		-.2ex}{2.3ex plus .2ex}{\normalsize\bf}}
\makeatother
\begin{document}
	
	\preprint{}
    \institution{ETH}{Institut für Theoretische Physik, ETH Zurich, CH-8093 Zürich, Switzerland}
	\institution{Imperial}{Abdus Salam Centre for Theoretical Physics, Imperial College London, SW7 2AZ London, UK}
	\title{Stringy Reggeons and High Energy Scattering}

	\authors{Chiara Cantoni\worksat{\ETH}, \, Shota Komatsu\worksat{\Imperial}, \, Ji Hoon Lee\worksat{\ETH}}

	\abstract{We revisit high-energy scattering of strings and branes from the worldsheet perspective. We first analyze the closed-string exchange between two relatively boosted D-branes. Combining worldsheet methods with Regge theory and adapting techniques developed in the analysis of polar states in AdS$_3$/CFT$_2$, we derive a novel representation of the amplitude as an infinite sum over on-shell closed strings with non-integer spin. The resulting expression resembles the extended Regge formula proposed by Mandelstam. We then identify the physical origin of each term in this expansion and construct the corresponding vertex operators explicitly. These \textit{stringy Reggeon vertex operators} provide a systematic generalization of the familiar Pomeron vertex operator to subleading Regge trajectories. We further develop a semiclassical description of these stringy Reggeons by constructing the associated classical solutions. Applying the same framework to string--brane and multi-string scattering, we use the Riemann-Hurwitz formula to argue that, although only the Pomeron contributes to tree-level low-multiplicity amplitudes, subleading stringy Reggeons can also contribute at higher genus or multiplicity. Finally, we relate our findings to ``higher sister trajectories'' previously identified in multi-Regge kinematics.
    
	}
	\date{}

	\maketitle
	
	\tableofcontents
	\newpage

\section{Introduction and summary}
Scattering amplitudes are perhaps the most basic and natural observables in quantum gravity in asymptotically flat spacetime, including string theory. Their
behavior in different kinematic limits can reveal important features of the
underlying dynamics. One particularly instructive example is the
\emph{Regge limit}, which has played a central role in the development
of scattering theory and string theory~\cite{Regge:1959mz,Gross:1987kza,Gross:1987ar}. 
For a $2\to2$ amplitude $\mathcal{A}(s,t)$, the Regge limit is defined by
$s\to\infty$ at fixed momentum transfer $t$. Physically, this corresponds to {\it high-energy near-forward limit}, where the total incoming energy is sent to infinity, while the scattering angle $\theta$ is sent to zero. Equivalently, it describes scattering of a projectile against  a highly boosted target particle and admits a description in terms
of scattering in a shock-wave background \cite{tHooft:1987vrq,DiVecchia:2023frv}. This perspective, together with the eikonal
approximation, has provided insight into the gravitational $S$-matrix
in both Einstein gravity and string theory; see, for
example,~\cite{Amati:1987uf,DiVecchia:2023frv,Haring:2024wyz}.
The Regge limit is also closely connected to the analytic structure of
scattering amplitudes in complex angular momentum $J$. When the leading
singularity is an isolated Regge pole at $J=\alpha(t)$, the amplitude in the limit
exhibits the power-law behavior
\begin{align}
    \mathcal{A}(s,t)\sim s^{\alpha(t)} .
\end{align}

In this paper, we study the Regge limit in perturbative string theory
for scattering from a highly boosted D-brane target. We consider both
closed strings and D-branes as projectiles. Related high-energy
string--brane and brane--brane processes have been studied
previously~\cite{Bachas_1996,DAppollonio:2010eikonal,fotopoulos_pomerons_2011,D_Appollonio_2013}. In particular, the leading Regge behavior of string--brane scattering
can be described by the {\it Pomeron vertex operator} $\mathcal{V}_P$, which also controls the leading Regge behavior of closed-string four-point amplitudes \cite{brower_pomeron_2007,D_Appollonio_2013},
\begin{align}
    \mathcal{V}_{P}
    \sim
    \left(
        \partial X^{+}\bar{\partial}X^{+}
    \right)^{1+\alpha't/4}
    e^{- i k\cdot X},
\end{align}
where $k$ is the momentum transfer, $t=-k^2$, and $X^\pm$ are light-cone
coordinates. This operator satisfies the on-shell condition but is not a standard local vertex operator since the exponent $1+\alpha' t/4$ is generally a non-integer.

Our main results and the organization of the paper are as follows.
\begin{itemize}
\item \textbf{Section \ref{sec:annulus}.}
We study closed-string exchange between two D-branes at large relative
boost. To analyze the cylinder amplitude systematically, we combine a
Sommerfeld--Watson transform in the oscillator level $N$ with a residue
formula for functions with a natural boundary, developed in the study
of polar states in AdS$_3$/CFT$_2$ \cite{Lee:2025veh,Lee:2026xzq}. This gives a representation of the
amplitude as a sum over on-shell closed-string with non-integer spin, together with a ``background
integral''. Unlike the standard Regge theory, the background contour can be pushed to arbitrarily
negative $\operatorname{Re}N$ while retaining convergence in the
large-boost limit. The resulting infinite sum extends the leading Regge
result in the literature \cite{Bachas_1996} to a systematic expansion in subleading
contributions.
The fact that the background contour can be pushed arbitrarily far is reminiscent of the extended Regge formula\footnote{The extended Regge formula uses Legendre functions of
the second kind, $Q$, in place of those of the first kind, $P$, in the
Sommerfeld--Watson transform.} proposed
by Mandelstam~\cite{MANDELSTAM1962254} and revisited recently in the context of the
$S$-matrix bootstrap~\cite{Eckner:2024ggx,Eckner_2025}.  

We also construct the classical solutions associated with each term in
the expansion. The leading Reggeon corresponds to a rotating folded string,
while the subleading Reggeons correspond to multiply folded
strings that trace the leading solution multiple times.

\item \textbf{Section \ref{sec: subleading}.}
We identify the physical origin of the terms in the expansion and
explicitly construct their vertex operators. These \emph{stringy Reggeon vertex
operators} extend the Pomeron vertex operator systematically to
subleading Regge trajectories.

\item \textbf{Section \ref{sec:stringbrane}.}
We apply the same method to the disk two-point amplitude for
string--brane scattering and find that only the Pomeron vertex operator
contributes.

\item \textbf{Section \ref{sec: general}.}
We explain the absence of subleading Reggeons in the disk two-point
amplitude through an analysis of the corresponding semiclassical
solutions. The solutions associated with subleading stringy Reggeons
are multiple covers of the leading Reggeon (i.e.~Pomeron) solution. The
Riemann--Hurwitz formula forbids such covers for the disk two-point
amplitude. We show, however, that they can exist at higher genus,
suggesting that subleading Reggeons contribute to higher-genus
string-brane amplitudes. 

We also contrast this behavior with the higher-genus Regge limit of
the closed-string four-point amplitude; see \cite{Banerjee:2024ibt}
for a one-loop analysis. The relevant classical solutions are likewise
multiple covers of the genus-zero solution, as in the high-energy
fixed-angle analysis of Gross and Mende~\cite{Gross:1987kza,Gross:1987ar,Sundborg:1988tb}.
There, the Regge limit is controlled by multiple-Pomeron exchange,
corresponding to multiple disconnected worldsheets. For the
string--brane amplitudes considered here, the worldsheet boundary
changes this picture in an important way. We expect the Regge limit to be controlled by
exchange of a single subleading Reggeon, represented by a connected
multiple cover of the leading Reggeon solution.

We then point out that, for higher-point closed-string amplitudes, the Riemann-Hurwitz formula allows the exchange of a single subleading Reggeon even at tree level. In fact, both the intercepts and slopes of these subleading stringy Reggeons agree with those of the ``higher sister trajectories'' previously identified in studies of higher-point amplitudes in the multi-Regge kinematics~\cite{Barratt:1977qb,Hoyer:1976xj,Hoyer:1976xw,Hoyer:1976ur,Carbon:1994nz,Carbon:1995az,Quiros:1978ds}.
\end{itemize}
Several directions remain for future investigation, including the
extension to superstrings and an explicit analysis of higher-genus
amplitudes.
\section{D-brane scattering and the extended Regge formula}\label{sec:annulus}

\begin{figure}[t]
    \centering
    \def\svgwidth{0.7\linewidth}
    \input{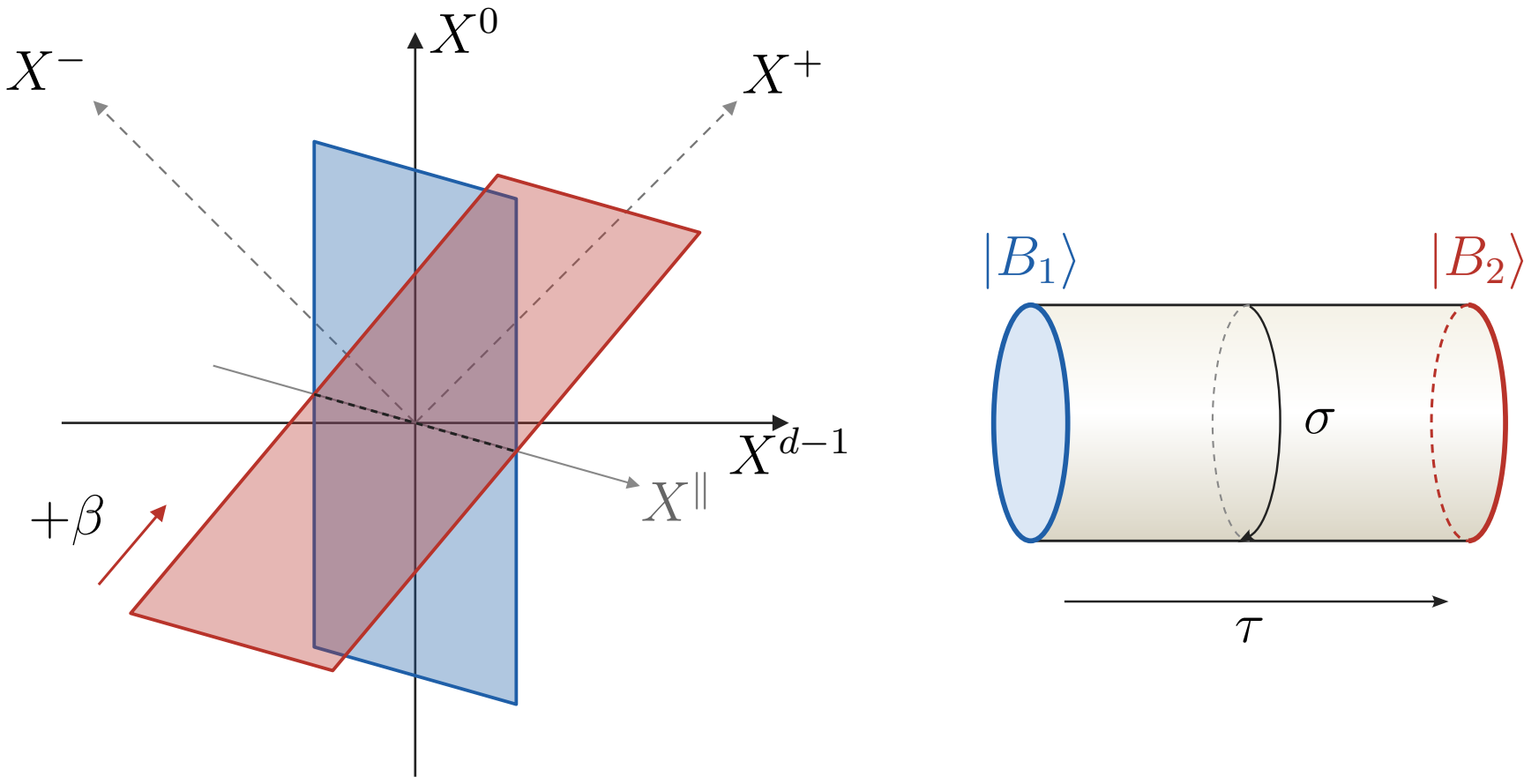}
    \vspace{0.5em}
    \caption{Scattering of two D-branes at large relative boost (left).
The leading contribution in string perturbation theory is given by a
cylinder diagram whose boundaries lie on the two D-branes (right).}
    \label{fig:setup}
    \vspace{1.5em}
\end{figure}

We begin with a simple physical picture (Figure \ref{fig:setup}): two D-branes
moving toward each other at very high energies, one
boosted along the $X^+$ direction and the other along
$X^-$. In perturbative string theory, the leading
interaction between them comes from the exchange of a closed
string. From the worldsheet point of view, this is described
by an annulus amplitude, with each boundary corresponding to the D-branes. Our goal is to understand what happens
to this scattering amplitude when the relative boost
becomes large.
Fortunately, Lorentz symmetry allows us to describe
the same process in a simpler frame: we can always
go to the rest frame of one of the D-branes, leaving
it static while the other moves with velocity $\beta$.
This is the setup we will use throughout this section.
Ultimately, to study the high energy scattering, we take the limit $\beta \rightarrow 1$.

\subsection{Annulus amplitudes for boosted D-branes: review}

To set the stage, let us first review the computation of the annulus amplitude for boosted D-branes \cite{Bachas_1996}. As is well-known, the annulus amplitude can be computed from two different perspectives. On one side, it can be viewed as a one-loop amplitude for open strings with the endpoints attached to two different D-branes. By interchanging the roles of the worldsheet coordinates $\tau$ and $ \sigma$,  the annulus amplitude can be seen as a tree-level amplitude of a closed string. We review the computation in both channels.

\subsubsection*{Open string channel}

Let $X^\mu$ be the string coordinates in the ``lab" frame in which one of the branes is static while the other is moving at a constant velocity $\beta=\tanh \eta$, where $\eta$ is the rapidity. We also introduce $\tilde{X}^\mu$; the string coordinates in the ``co-moving" frame in which the boosted D-brane becomes static. The transformation between the two frames is given by
\begin{equation}
    \begin{pmatrix}
        \tilde{X^0} \\ \tilde{X}^i \\ \tilde{X}^{d-1}
    \end{pmatrix} =  \begin{pmatrix}
        \cosh{\eta}&  & -\sinh{\eta} \\ & \mathbf{0}& \\  -\sinh{\eta} & &\cosh{\eta}
    \end{pmatrix} \begin{pmatrix}
        {X^0} \\ X^i\\  {X^{d-1}} 
    \end{pmatrix} \quad i = 1,\dots, d-2
    \label{boost transformation}
\end{equation} 
The boundary conditions for an open string with one endpoint attached to a static D-brane and the other endpoint attached to the moving D-brane are
\begin{alignat}{3}
    \partial_\sigma X^{0,\dots, p} |_{\sigma =0} &= 0, &\qquad \delta X^{ p+1, \dots , d-1}|_{\sigma=0}&=0,  &\qquad \sigma &= 0, \label{bc in S} \\
    \partial_\sigma \tilde{X}^{0,\dots, p} |_{\sigma =\pi}&= 0, &\qquad \delta \tilde{X}^{ p+1, \dots , d-1}|_{\sigma=\pi}&=0, &\qquad \sigma &=\pi.
    \label{bc in tildeS}
\end{alignat}
The coordinates $X^\mu$, $\mu = 1, \dots, d-2$ have Neumann or Dirichlet boundary conditions at both ends and are given by the standard mode expansions. Instead, the boost shifts the mode numbers of the light-cone coordinates by $\pm i \epsilon$, such that the mode expansions of $X^{\pm} = X^0 \pm X^{d-1}$  are given by
\begin{equation}
\begin{aligned}
    X^\pm &=i \sqrt{\alpha'} \sum_{n \in \bZ} \left[ \frac{a_{n+i \epsilon}}{n+i\epsilon } e^{-i(n+i\epsilon)\sigma^\pm} + \frac{\tilde{a}_{n-i \epsilon}}{n-i\epsilon } e^{-i(n-i\epsilon)\sigma^\mp} \right],  
\end{aligned}
\end{equation}
where
\begin{equation}
    \epsilon := \frac{1}{2\pi} \ln \frac{1+\beta}{1-\beta} \equiv \frac{\eta}{\pi},
\end{equation}
and $\sigma^\pm = \tau \pm \sigma$.
The reality condition imposes  $a^{\dagger}_{n+i \epsilon } =a_{-n+i \epsilon} $ and $\tilde{a}^{\dagger}_{n-i \epsilon} =\tilde{a}_{-n-i \epsilon} $, 
and 
the canonical commutation relations imply that 
\begin{equation}
    [a_{n+i \epsilon}, \tilde{a}_{m-i \epsilon}]= (n+ i \epsilon)\delta_{m+n,0}.
\end{equation}

The effect of the boost can be interpreted as placing the stretched strings in a twisted sector associated with a rotation by an imaginary angle.
The light-cone contribution to the open-string Hamiltonian is 
\begin{equation}
    H^{(\pm)} = \sum_{n=1}^\infty \left( a_{n+i \epsilon}^*\tilde{a}_{n-i \epsilon} + \tilde{a}_{n-i \epsilon}^*a_{n+i \epsilon} \right) + \tilde{a}_{-i \epsilon}^*a_{+i \epsilon} + \frac{i\epsilon(1-i\epsilon)}{2} -\frac{1}{12},
\end{equation}
and adding the standard contribution from the transverse coordinates
$X^\mu$ ($\mu=1,\ldots, d-2$) gives the full Hamiltonian $H$. The one-loop vacuum amplitude
is then 
\begin{align}
\begin{aligned}
    \mathcal{A}^{(o)} &= \int_0^{\infty} \frac{dt}{t}\mathrm{Tr}_{\mathcal{H}_o} \left[ e^{-2 \pi t H}\right], \\ &=
    4V_{p} \int_0^{\infty} \frac{dt}{t}\frac{1}{(8\pi^2\alpha't)^{p/2}} e^{-\frac{t}{2 \pi \alpha'}x^2} \frac{1}{\eta(it)^{21}} \frac{1 }{\vartheta_{11}(\epsilon t, it)} e^{-\pi t\epsilon^2} .
    \end{aligned}
    \label{cylinder amplitude open channel}
\end{align}
Here $V_p$ is the worldvolume of Dp-branes and $x$ is the distance between the two D-branes in the transverse direction (see Figure \ref{fig:setup}).

\subsubsection*{Closed string channel}

In the closed string channel, D-branes are described by the boundary states \cite{blumenhagen_basic_2013}\footnote{The boundary state describing the boosed D-brane is derived from the corresponding expression for the static case.}
\begin{alignat}{2}
    \ket{B_1} &= \frac{1}{\mathcal{N}_{1}} \delta^{p+1}( p_\parallel)\exp{\left( -\sum_{k=1} \frac{1}{k } \alpha_{-k}^\mu D_{\mu \nu} \bar{\alpha}_{-k}^\nu \right)}\ket{x^i_1}, \quad  &D_{\mu \nu } &= ( \eta_{\mu \nu} , -\delta_{\mu \nu}),\\
    \ket{B_2} &= \frac{1}{\mathcal{N}_{2}} \delta^{p+1}( \tilde{p}_\parallel)\exp{\left( -\sum_{k=1} \frac{1}{k } \alpha_{-k}^\mu S_{\mu \nu} \bar{\alpha}_{-k}^\nu \right)}\ket{x^i_2},  \quad &S_{\mu \nu } &= (\Lambda^T D \Lambda)_{\mu \nu},
    \label{definition of the bundary states}
\end{alignat}
corresponding respectively to the static D-brane $\ket{B_1}$ and the moving D-brane $\ket{B_2}$. 
The second line is obtained by conjugating  $D_{\mu \nu }$ with the Lorentz boost.
The amplitude is given by the overlap
\begin{equation}
    \mathcal{A}^{(c)} = \int_0^\infty d \ell \int_{-\pi}^\pi \frac{d \theta}{ 2 \pi } \bra{B_2} q^{L_0 + \bar L_0 - \frac{c+ \bar c }{24}} e^{i \theta(L_0 - \bar L_0)} \ket{B_1}, \qquad q = e^{-2 \pi \ell},
    \label{amplitude in the closed string channel (initial expr)}
\end{equation}
where the integration over $\theta$ imposes level matching. To evaluate \eqref{amplitude in the closed string channel (initial expr)}, we separately consider the contribution from the oscillator modes and the contribution from the zero modes. 
The former is obtained by acting with the Virasoro modes $L_0 $ and $  \bar L_0$ on the boundary states and reads
\begin{equation}
    \prod_{k=1}^\infty\left(\frac{1}{1- q^{2k}}\right)^{24} \frac{1}{1- e^{2\eta}q^{2k}} \frac{1}{1- e^{-2\eta}q^{2k}}.
\end{equation}
Ghosts contribute with $\eta(2 i \ell)^2$, and the contribution from the zero modes reads
\begin{equation}
\braket{x_2|e^{-\pi \ell \alpha' p^2}|x_1} =
      \frac{V_{p}}{\sinh{\eta}}\left( \frac{1}{4\pi^2\ell \alpha'} \right)^{\frac{24-p}{2}} e^{-\frac{(x_2^a-x_1^a)^2}{4\pi \ell \alpha'}} ,
\end{equation}
where the worldvolume of the D-brane $V_p$ arises from the Neumann directions, the factor $1/ \sinh{\eta}$ from the light-cone directions, and the remaining part of the expression arises from the Dirichlet directions. Therefore, the amplitude reads
\begin{multline}
    \mathcal{A}^{(c)} =\frac{1}{\mathcal{N}_1 \mathcal{N}_2} \frac{V_{p}}{\sinh\eta}   \\ \int_0^\infty d \ell  \, e^{4\pi \ell}\left( \frac{1}{4\pi^2\ell \alpha'} \right)^{\frac{24-p}{2}} e^{-\frac{x^2}{4\pi \ell\alpha'}} \prod_{k=1}^\infty\left(\frac{1}{1- q^{2k}}\right)^{22} \frac{1}{1- e^{2\eta}q^{2k}} \frac{1}{1- e^{-2\eta}q^{2k}}, 
\end{multline}
where $x^2 =(x_2^a-x_1^a)^2$ and it can be written in a more compact form as
\begin{equation}
   \mathcal{A}^{(c)} = \frac{2i \,V_{p}}{\mathcal{N}_1 \mathcal{N}_2} \frac{1}{(4\pi^2\alpha')^{\frac{24-p}{2}}} \int_0^{\infty } d\ell\, \frac{1}{\ell^{\frac{24-p}{2}} }e^{-\frac{x^2}{4\pi  \ell \alpha' }} \frac{1}{\eta(2i\ell)^{21}} \frac{1}{\vartheta_{11}(i\epsilon , 2i\ell)}.
   \label{cylinder amplitude closed channel}
\end{equation}
Through the modular transformation $\ell = \frac{1}{2t}$, we can fix the normalization factor of the boundary states by imposing the worldsheet duality, resulting in $  \mathcal{N}_1 \mathcal{N}_2 = 2^{10} (4\pi^2 \alpha ' )^{p-12}$.

\subsubsection*{Imaginary part}

The amplitude $\mathcal{A}^{(o)}$ has simple poles at $t = \frac{l}{\epsilon}$ with $l= 1, 2, \dots$, giving rise to an imaginary part of $\mathcal{A}^{(o)}.$\footnote{This is in the Feynman prescription where we decompose the contribution from the poles $t = \frac{l}{\epsilon}$ along the original contour in $t$ into a real principal value part and an imaginary part.} Notice that this differs from th annulus amplitude with static D-branes. Indeed, when the D-branes are moving, they can transfer enough energy to the strings that are stretched between them, so that they are no longer virtual, but can absorb enough energy to become real open strings going on-shell \cite{Bachas_1996}. By computing the residues at these poles, we obtain
\begin{align}
    \text{Im }\mathcal{A}^{(o)} &=  \frac{2 V_p}{(8 \pi ^2 \as)^{\frac{p}{2}}} \sum_{l =1}^\infty (-1)^{l+1} \frac{1}{l } \left(\frac{\epsilon}{l}\right)^{p/2} e^{-\frac{x^2l}{2 \pi \alpha' \epsilon }} e^{ - \pi l\epsilon }{\eta(il/\epsilon)}^{-24} .
    \label{Imaginary part of the annulus amplitude from the open string perspective}
\end{align}
The physical interpretation given by Bachas \cite{Bachas_1996} is as follows: a pair of virtual open strings stretching between the two D-branes can be produced from the vacuum. The energy required for their production is extracted from the kinetic energy of the moving D-brane, leading to a dissipative effect that tends to slow its motion. Remarkably, the inelastic channel does not open when the impact parameter $b^2 \equiv x^2$ is of the order of the string scale. Instead, there is an amplification factor, such that the open string production can become important already at a particular scale $b^2\sim \as \eta $ \cite{DiVecchia:2023frv}.
Its T-dual counterpart, which has been studied before, see, for instance, \cite{Bachas:1992bh, Bachas:1992zr}, is given by the open string pair production rate in a constant electric field, which is also known as the Schwinger effect in the context of string theory. In the infinite boost limit $\eta \rightarrow \infty$, the amplitude is dominated by the $l=1$ term, corresponding to a long cylinder since $t \to 0$ in this limit.

In the closed string channel $\cA^{(c)}$, there is a richer structure of simple poles located at 
\begin{equation}
    e^{-4 \pi k \ell+2 \pi \epsilon}=1 \, \, \Rightarrow \ell = \frac{\epsilon}{2k}- \frac{im}{2k}, \qquad m \in \bZ 
\end{equation}
which again arises from $\vartheta_{11}$. Considering again only the poles along the original integration contour in $\ell$, we can evaluate the imaginary part via the residues at these poles and obtain
\begin{multline}
    \text{Im }\mathcal{A}^{(c)}= \frac{V_p}{2^{12} (4 \pi ^2 \as)^{p/2}}\sum_{l=1}^\infty \frac{1}{l} \left(\frac{2l}{\epsilon}\right)^{\frac{24-p}{2}} \frac{e^{-\frac{x^{2}}{2 \pi \alpha^{\prime}} \frac{l}{\epsilon}}}{\sinh (\pi \epsilon)}  e^{2 \pi \frac{\epsilon}{l}}   \\ \prod_{\substack{k=1 \\ k \neq l}}^{\infty} \frac{1}{1- e^{-2 \pi \epsilon\left(\frac{k}{l}-1\right)}} \prod_{k=1}^{\infty} \frac{1}{\left(1-e^{-2 \pi \epsilon\left(\frac{k}{l}+1\right)}\right)\left(1- e^{-2 \pi \epsilon \frac{k}{l}}\right) ^{22}}.
    \label{Imaginary part of the annulus amplitude from the closed string perspective}
\end{multline}
One can show that \eqref{Imaginary part of the annulus amplitude from the open string perspective} is equal to \eqref{Imaginary part of the annulus amplitude from the closed string perspective}, as expected from the worldsheet duality.

\subsection{Worldsheet instantons and Regge behavior}
\label{subsec: worldsheet instantons}

Building on \cite{Ba_ar_2012,Gordon:2017dli}, we identify the pole contributions in \eqref{Imaginary part of the annulus amplitude from the open string perspective} with semi-classical worldsheet instantons in the Schwinger mechanism in the T-dual picture.
In particular, we show that evaluating the classical worldsheet action at the instanton solutions reproduces the Regge behavior in momentum space, that is, the non-perturbative contribution in the exponent $e^{-\frac{x^2 l}{2 \pi \as \epsilon}}$ in \eqref{Imaginary part of the annulus amplitude from the open string perspective}.

Under T-duality along the $X^{d-1}$ direction, the boundary conditions \eqref{bc in S} and \eqref{bc in tildeS} become 
\begin{alignat}{2}
    &\partial_\sigma X^0 |_{\sigma=0} = 0, &\qquad  \partial_\sigma Y |_{\sigma=0} &= 0 \\
    \partial_\sigma X^0 \cosh{\eta} & - \partial_\tau Y \sinh{\eta } |_{\sigma=\pi} =0, &\qquad  \partial_\sigma Y\cosh{\eta} & - \partial_\tau X^0\sinh{\eta } |_{\sigma=\pi} =0
\end{alignat}
which are reproduced by adding a boundary term to the Polyakov action 
\begin{equation}
    S = \frac{1}{4 \pi \as } \int_0^t d\tau \int_0^\pi d\sigma  \, \partial_\alpha X^\mu \partial^\alpha X_\mu + \frac{E}{2} \int_0^t  d \tau ( Y \partial_\tau X^0 - X^0 \partial_\tau Y)|_{\sigma=\pi},
\end{equation}
where $E= \frac{1}{2 \pi \as} \tanh{\eta}$. In order to reproduce \eqref{Imaginary part of the annulus amplitude from the open string perspective}, we evaluate the path integral in the saddle-point approximation. We therefore proceed in the Euclidean description and write the action in the following form 
\begin{equation}
    S_E = \frac{1}{4 \pi \as } \left( I_\sigma t + \frac{I_u}{t} \right) + \frac{E}{2} \int_0^1  d u ( Y \partial_u X^0 - X^0 \partial_u Y)|_{\sigma=\pi},
\end{equation}
where $\tau = tu$ and 
\begin{align}
    I_\sigma = \int _0^\pi d \sigma \int_0^1 du \, \partial_\sigma X \cdot  \partial_\sigma X, \qquad
     I_u = \int _0^\pi d \sigma \int_0^1 du \, \partial_u X \cdot  \partial_u X . 
     \label{Iu and Isigma}
\end{align}
The saddle point of the $t$-integral is given by 
\begin{equation}
    t = \sqrt{\frac{I_u}{I_\sigma }}.
\end{equation}
Inserting this back into the amplitude, we find the equations of motion 
\begin{equation}
    \frac{I_\sigma }{I_u} \partial_u^2 X^\mu  +  \partial_\sigma^2 X^\mu = 0,
\end{equation}
with boundary conditions at $\sigma = \pi$
\begin{equation}
    \sqrt{\frac{I_u}{I_\sigma}} \partial_\sigma X_E^0 + 2 \pi \as E \partial_u Y |_{\sigma=\pi}= 0, \qquad  \sqrt{\frac{I_u}{I_\sigma}} \partial_\sigma Y - 2 \pi \as E \partial_u X_E^0|_{\sigma=\pi} = 0,
\end{equation}
and Dirichlet boundary conditions at $X^\perp$, which impose $X^\perp= x \sigma / \pi $.
We make the following ansatz for the solution 
\begin{equation}
    X_E^0 = R(\sigma ) \cos ( 2 \pi l u), \qquad Y = R(\sigma ) \sin( 2 \pi l u).
    \label{Ansatz of the T-dual solution}
\end{equation}
Consequently, we are left to solve
\begin{equation}
    R''( \sigma ) - ( 2 \pi l)^2\frac{I_\sigma}{I_u} R(\sigma ) = 0,
\end{equation}
with the conditions 
\begin{equation}
    \sqrt{\frac{I_u}{I_\sigma }} R' ( \pi  ) + 4  \pi^2 l \as E \, R(\pi)=0, \qquad R'(0) =0.
\end{equation}
Solving for $R(\sigma)$ we find 
\begin{equation}
    R(\sigma) = A \cosh ( w \sigma ), \qquad w^2 = (2 \pi l )^2 \frac{I_\sigma }{I_u}= \left(\frac{\eta }{\pi }\right)^2.
    \label{R solution}
\end{equation}
Inserting \eqref{R solution} into \eqref{Iu and Isigma}, we obtain
\begin{equation}
    I_\sigma = \frac{x^2 }{\pi } + A^2 w^2 \left( \frac{1}{4w} \sinh{(2 w \pi)} - \frac{\pi }{2} \right), \qquad I_u = (2 \pi n A)^2 \left( \frac{1}{4w} \sinh{(2 w \pi)} + \frac{\pi }{2}  \right).
\end{equation}
Imposing consistency with \eqref{R solution}, we find $A = x/ w\pi $, and the saddle point becomes 
\begin{equation}
    t = \frac{2 \pi l }{w}.
\end{equation}
Then, the value of the on-shell action $S_E$ is therefore obtained as 
\begin{equation}
    S_E = \frac{l x^2}{2 \as \eta },
\end{equation}
which agrees with the exponent in \eqref{Imaginary part of the annulus amplitude from the closed string perspective} and shows that the Regge behavior of the amplitude is driven by the Schwinger mechanism of pair creating strings.

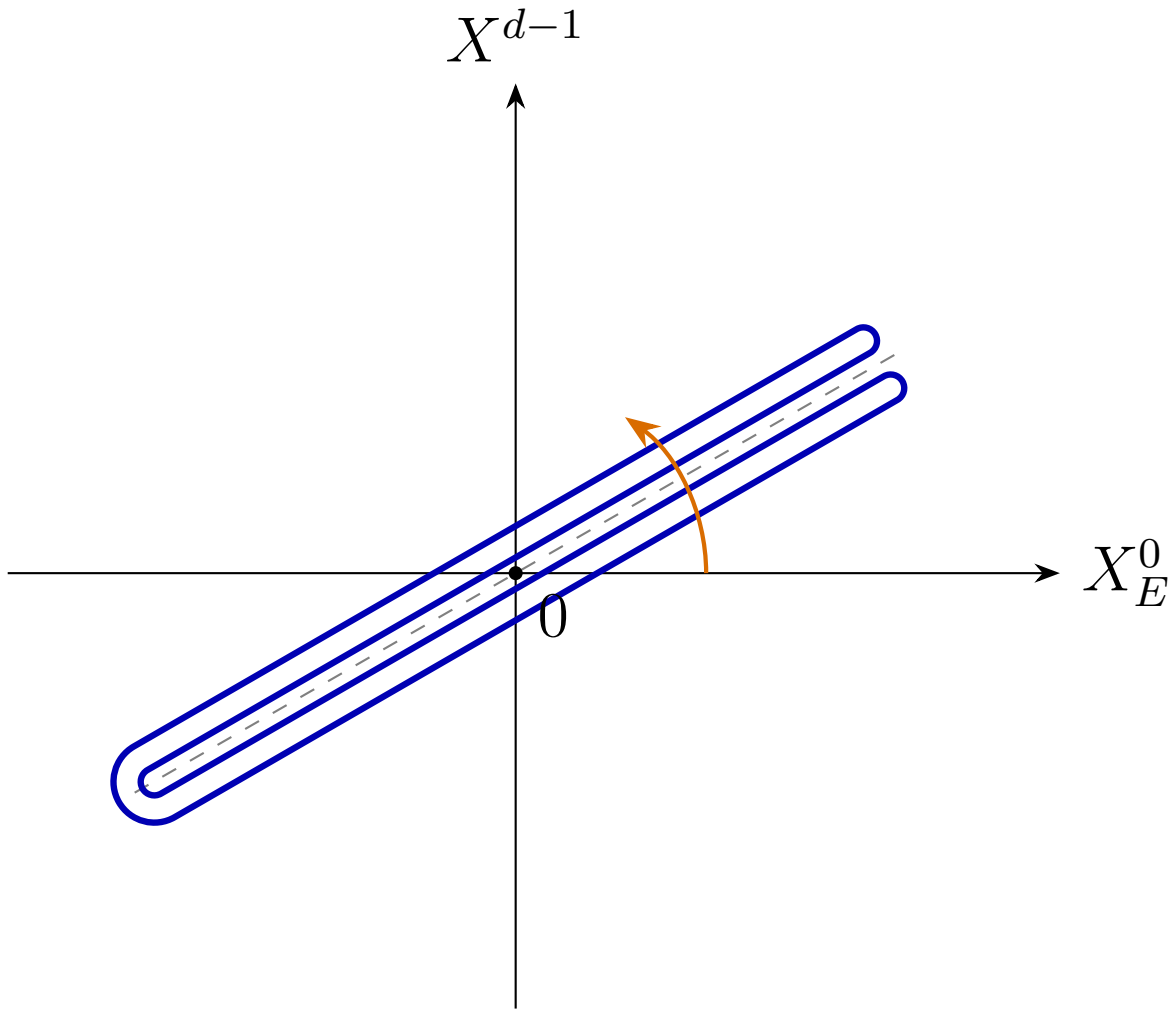
\begin{figure}[t]
    \centering
    \begin{tikzpicture}[
        >=Stealth,
        scale=1.2,
        axis/.style={->, thin},
        string/.style={
            blue!70!black,
            very thick,
            line cap=round,
            line join=round
        },
        rotation/.style={->, orange!85!black, thick}
    ]

        \draw[axis] (-2.8,0) -- (3.0,0)
            node[right] {$X_E^0$};
        \draw[axis] (0,-2.4) -- (0,2.7)
            node[above] {$X^{d-1}$};

        \draw[gray, dashed] (-2.1,-1.21) -- (2.1,1.21);

        \begin{scope}[rotate=30]
            \draw[string]
                (-2.3, 0.225) -- (2.3, 0.225)
                arc[start angle=90, end angle=-90, radius=0.075]
                -- (-2.3, 0.075)
                arc[start angle=90, end angle=270, radius=0.075]
                -- (2.3,-0.075)
                arc[start angle=90, end angle=-90, radius=0.075]
                -- (-2.3,-0.225)
                arc[start angle=-90, end angle=-270, radius=0.225]
                -- cycle;
        \end{scope}

        \draw[rotation] (1.05,0)
            arc[start angle=0, end angle=55, radius=1.05];
        \node[orange!85!black] at (1.3,0.8) {};

        \fill (0,0) circle (1.1pt);
        \node[below right] at (0,0) {$0$};

    \end{tikzpicture}
    \vspace{0.5em}
    \caption{A rotating, multiply folded closed string in the
    $X_E^0$--$X^{d-1}$ plane.}
    \label{fig:rotating-folded-string}
    \vspace{1.5em}
\end{figure}

Starting from \eqref{Ansatz of the T-dual solution}, we can compute $X^{d-1}$ back in the original frame prior to applying T-duality. Solving 
\begin{equation}
    \partial_\sigma Y = -i \partial_\tau X^{d-1}, \quad \partial_\tau Y = i \partial_\sigma X^{d-1},
\end{equation}
we find 
\begin{equation}
 X_E^0 (\tau , \sigma ) = \frac{x}{\pi w}  \cosh{w \sigma }\cos w \tau, \quad 
    X^{d-1}(\tau , \sigma )  = -i \frac{x}{\pi w} \cos { w \tau } \sinh{w \sigma }
\end{equation}
Now, through worldsheet duality we can also find closed string worldsheet instantons accounting for the Regge behavior. By rescaling $\sigma,\tau$ according to closed string parametrization, so that $\sigma \in [0,2 \pi)$ and  $\tau \in [0, \pi w/l]$ we have 
\begin{equation}
    X^0 (\tau , \sigma ) = i\frac{x}{\pi w}  \cosh{l\tau }\cos l \sigma, \quad 
    X^{d-1}(\tau, \sigma )=-i\frac{x}{\pi w} \sinh l \tau \cos{l \sigma }, \quad X^\perp ( \tau , \sigma ) = \frac{l x \tau }{\pi w}
\end{equation}
where $X^0 = i X^0_E$. Upon continuation to Lorentzian worldsheet time, this solution describes a rotating, multiply folded string in the $X_{E}^{0}-X^{d-1}$ plane, see Figure \ref{fig:rotating-folded-string}.

The Lorentzian on-shell action in the closed string channel reads 
\begin{equation}
    S = \frac{1}{4 \pi \as } \frac{l^2}{w^2}\int_0^{\frac{i\pi w}{l}} dt_L \int_0^{2 \pi} d\sigma \frac{x^2}{\pi^2} \, (1- \cos{2 l \sigma}) = \frac{i x^2 l }{2 \as \eta },
\end{equation}
reproducing the Regge behavior. The string coordinates $X^0$ and $X^{d-1}$ are $2 \pi $-periodic in $t_L$ and in $\sigma $ and are invariant under simultaneous shifts $t_L \rightarrow  t_L - \frac{\pi a}{l}$ with  $\sigma  \rightarrow  \sigma  - \frac{\pi a}{l}$ and  $t_L \rightarrow  t_L - \pi m$ with  $\sigma  \rightarrow  \sigma  - \pi m  $ with $m, a \in \mathbb{N}$ and $a \leq l$. Combining these two transformations, $ t_L(w) \rightarrow t_L - \frac{\pi a}{l} - \pi m $, is equivalent to a shift that rescales $w$ as $w \rightarrow w + i a + i lm$, which can be expressed in terms of $\eta$ as $ \eta \rightarrow \eta + i \pi ( lm  + a)$. We find the action
\begin{equation} \label{eq: instanton action}
    iS(\eta) \rightarrow  iS(\eta + i \pi ( lm +a))= - \frac{l x^2}{2 \as ( \eta + i \pi (lm+a))}.
\end{equation}
In Section \ref{subsec: large boost}, we will identify this action with that appearing in the classical term of the large boost expansion of the cylinder amplitude.

\subsection{Large boost expansion of the annulus amplitude}
\label{subsec: large boost}

In this subsection, we derive a novel representation of the annulus amplitude in the large boost limit, i.e.\ high energy limit, as an infinite sum over on-shell closed strings with non-integer spin.

Let us take a step back and start from the amplitude in \eqref{amplitude in the closed string channel (initial expr)}, where the contribution from the oscillator modes has already been evaluated 
\begin{multline}
    \mathcal{A} = \frac{1}{2^{10} (4\pi^2 \alpha ' )^{p-12}}\int_0^\infty d \ell \int_{-\infty}^\infty \frac{d^dp}{(2 \pi )^d} \delta^{p+1}(p_\parallel)\delta^{p+1}(\Lambda p_\parallel) e^{-p^2 \pi \as \ell }e^{ip\cdot x}  \\ \times q^{-2}\prod_{k=1}^\infty \left( \frac{1}{1-q^{2k}}\right)^{22}\frac{1}{1-zq^{2k}}\frac{1}{1-z^{-1}q^{2k}},
    \label{Annulus Amplitude starting point for SW}
\end{multline}
where we recall that $q=e^{-2 \pi \ell}$ and define $z= e^{2 \eta}$. Instead of computing the zero mode contribution, we first perform a $q$-expansion of the amplitude, and for simplicity we evaluate the momentum integral along the longitudinal and light-cone directions. After integrating over the moduli space, we find
\begin{equation}
    \mathcal{A} \propto  -\frac{V_{p}}{\sinh \eta}\int_{-\infty}^{\infty} \frac{d^{d_\perp}p}{(2 \pi )^{d_\perp}}  \sum_{N=-2}^{\infty}  P_N (z) \frac{1}{ \pi \alpha'(p^2+ 2N/\alpha')} e^{i p \cdot x},
    \label{Amplitude before SW}
\end{equation}
where $P_N(z)$ is a coefficient of $q^{N}$ in the $q$-expansion of the second line of \eqref{Annulus Amplitude starting point for SW}.
 The $q$-expansion provides a natural physical interpretation of the string amplitude in terms of the propagation of intermediate string states; however, as we discuss below, at high energies this sum becomes increasingly difficult to handle, since an increasing number of terms contribute to the amplitude. 

\subsubsection*{An alternative residue formula}

In the large boost limit, the sum in \eqref{Amplitude before SW} shows a similar behavior to the partial wave expansion at high energies in the Regge theory \cite{Collins:1977jy, Gribov_2003}. There, the asymptotic behavior of the scattering amplitude is encoded in the collective contribution of many terms in the partial wave expansion, which makes the discrete sum not particularly convenient. Indeed, for large $z$, we have
\begin{equation}
    P_N(z) \sim z^N, 
\end{equation}
similarly to that of the Legendre polynomials. Thus, if we want to continue working with the discrete sum representation, we should take into account terms at many different $N$ in the amplitude.

In Regge theory, the solution to this issue is to use the Sommerfeld–Watson transform to replace the discrete sum over integer angular momenta with a contour integral in the complex angular-momentum plane. The advantage of this representation becomes clear once one deforms the integration contour. Indeed, each singularity of the partial wave amplitude that is encountered produces an additional isolated contribution to the scattering amplitude of the form $s^{\alpha(t)}$. The leading one, corresponding to the rightmost singularity in the complex angular momentum plane, controls the asymptotic behavior of the amplitude.

Let us apply the same procedure to \eqref{Amplitude before SW}. Define the coefficient
\begin{equation}
    a_N(p^2) := \frac{1}{ (p^2+ 2N/\alpha')},
\end{equation}
whose analytic continuation $a(N, p^2)$ is straightforward. The singularity of $a(N, p^2)$ will give rise to a Regge pole, in analogy to the singularities of the partial wave amplitudes. To perform a Sommerfeld-Watson transform of the amplitude, we also require an analytic continuation of the Laurent coefficients $P_N(z)$, which is not as immediate. The coefficients $P_N(z)$ are given by the contour integral
\begin{equation}
    P_N(z) = \frac{1}{2 \pi i}  \oint_0  \frac{dq}{q^{N+3}}\prod_{k=1}^\infty \left( \frac{1}{1-q^{2k}}\right)^{22}\frac{1}{1-zq^{2k}}\frac{1}{1-z^{-1}q^{2k}} \equiv  \frac{1}{2 \pi i}  \oint_0 dq \, f(q),
    \label{PN contour integral}
\end{equation}
with the contour encircling the pole at $q=0$. The integrand $f(q)$ has two infinite sequences of simple poles
\begin{equation} \label{pole sequence annulus}
     q = e^{i\pi n/k} z^{\frac{1}{2k}}, \quad q = e^{i\pi n/k} z^{-\frac{1}{2k}}, \quad n = -k,\cdots,k-1,
\end{equation}
labeled by $k=1,2,3,\cdots$, as well as a dense set of essential singularities that form a natural boundary of $f(q)$ on the unit circle $|q|=1$. We are interested in the large boost limit where $z = e^{2 \eta} > 1$ at positive rapidity $\eta > 0$. The two infinite sequences of poles in \eqref{pole sequence annulus} accumulate on the unit circle $|q|=1$. For $z>1$, the latter sequence of poles $q = e^{i\pi n/k} z^{-\frac{1}{2k}}$ in \eqref{pole sequence annulus} lies inside the unit circle while the former sequence $q = e^{i\pi n/k} z^{\frac{1}{2k}}$ lies outside it. 

Clearly, the analytic structure of $f(q)$ forbids us from applying the usual Cauchy residue formula to the integral, where we deform the contour in \eqref{PN contour integral} to express it as a sum over contributions from residues at $q \neq 0$. Hence, we should find a different way to obtain an analytic continuation of the Laurent coefficients. We adopt an alternative residue formula that was discussed in the analysis of polar states in AdS$_3$/CFT$_2$ \cite{Lee:2025veh,Lee:2026xzq}. In those works, it was found that, for a class of functions that includes our $f(q)$ in \eqref{PN contour integral}, only the residues at the poles in $q$ located inside the natural boundary $|q|=1$ contribute to the series coefficients of $P_N(z)$ in either $1/z$ or $z$ (corresponding to the regimes $|z|>1$ and $|z|<1$, respectively). That is, it holds that
\begin{equation}
     P_N(z) =- \sum_{l \in I} \mathrm{Res }_{q= q_l} f(q) ,
     \label{statement to get PN}
\end{equation}
where we defined the index set $I$ such that $|q_l|<1$ for $l \in I$. If we restrict to $z>1$, the set $I$ corresponds to the latter sequence of poles in \eqref{pole sequence annulus}:
\be
I = \left\{ \, q_{k,n} = e^{i\pi n/k} z^{-\frac{1}{2k}} \ \, \bigg| \, \ \begin{matrix} n = -k,\cdots,k-1 \\ k = 1,2,3, \cdots \end{matrix} \, \right\}.
\ee
Using this alternative residue formula, we find that the natural analytic continuation of the coefficients $P_N(z)$ is given by
\begin{multline}
    P_N(z) = \sum_{l=1}^\infty \sum_{n=-l}^{l-1} \frac{1}{2l} z^{\frac{N+2}{2l}} e^{-i\pi n (N+2)/l} \\ \times  \prod_{k=1}^\infty \left(\frac{1}{1-z^{-k/l}e^{2\pi i n k /l}} \right)^{22}\frac{1}{1-z^{-1-k/l}e^{2\pi i n k /l}}\prod_{\substack{k=1 \\ k \neq l}}^\infty \frac{1}{1-z^{1-k/l}e^{2\pi i n k /l}}.
    \label{PN(z)}
\end{multline}
The right-hand side agrees, a\textit{s a power series in $1/z$}, with $P_N(z)$ of \eqref{PN contour integral} for all integers $N$, while each summand of \eqref{PN(z)} admits an analytic continuation to complex $N$. Explicit demonstrations of the equality \eqref{PN(z)} at low values of $N$ are given in Appendix \ref{Further developments for the Sommerfeld-Watson transform of the annulus amplitude}.

\begin{figure}[tbp]
    \centering
     \begin{tikzpicture}[x=0.72cm,y=0.72cm, line cap=round,line join=round, >=Stealth]

  \newcommand{\cerchio}[2]{%
    \draw[red,line width=\spesslineecolorate]
      ([shift={(#1,#2)}]0:0.48) arc[start angle=0,end angle=365,radius=0.48];
    \draw[red,line width=\spesslineecolorate,-{Straight Barb[length=3pt,width=5pt,line width=\spesslineecolorate]}]
      ([shift={(#1,#2)}]9:0.48);
    \fill[blue] (#1,#2) circle (\Rbluedot);
  }

  \def\spesslineenere{0.7pt}
  \def\spesslineecolorate{1pt}
  \def\Rbluedot{0.1}
  \def\Rblackdot{0.08}

  \draw[black,line width=\spesslineenere,->] (-3.0,0) -- (7.35,0);
  \draw[black,line width=\spesslineenere,->] (0,-1.2) -- (0,1.5);

  \draw[green!65!black, line width=\spesslineecolorate]
    (7.0, 1) -- (-1.7, 1)
    arc[start angle=90, end angle=270, radius=1]
    -- (7.0,-1);

  \draw[green!65!black, line width=\spesslineecolorate,
        -{Straight Barb[length=3pt,width=5pt,line width=\spesslineecolorate]}]
    (3.65, 1) -- (4.15, 1);
  \draw[green!65!black, line width=\spesslineecolorate,
        -{Straight Barb[length=3pt,width=5pt,line width=\spesslineecolorate]}]
    (4.15,-1) -- (3.65,-1);

  \foreach \n/\x in {-2/-1.5, - 1/-0.75, 0/0, 1/0.75, 2/1.5, 3/2.25, 4/3.0, 5/3.75, 6/4.5, 7/5.25, 8/6.0, 9/6.75} {
    \fill[black] (\x,0) circle (\Rblackdot);
    \node[black, font=\small, below=3pt] at (\x,0) {$\n$};
  }

  \node[black,font=\bfseries\large] at (7.1,1.45) {\small$N$};
  \draw[black,line width=0.7pt] (6.78,1.6) -- (6.78,1.1) -- (7.28,1.1);
\end{tikzpicture}
\par\vspace{1em}
\caption{Integration contour $\mathcal{H}$ in the Sommerfeld–Watson representation \eqref{Sommerfeld-Watson transform}.}
\label{hankel contour}
\par\vspace*{1.5em}
\end{figure}
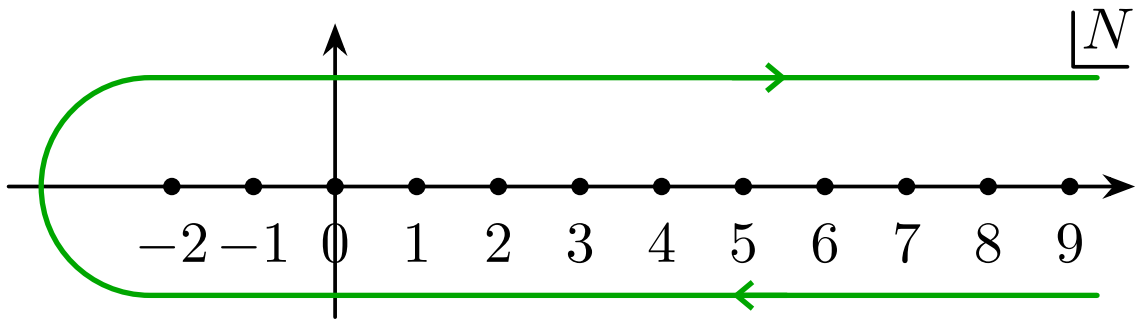

With the analytic continuation in place, we can now perform the Sommerfeld-Watson transform of \eqref{Amplitude before SW}, which reads
\begin{equation}
    \mathcal{A} \propto \frac{i}{2}\frac{V_{p}}{\sinh \eta}\int \frac{d^{d_\perp}p}{(2 \pi )^{d_\perp}} \int_{\mathcal{H}} dNe^{i p \cdot x} \frac{P_N (z)}{\sin{(N \pi)}}\frac{1}{ \pi \alpha'(p^2+ 2N/\alpha')},
    \label{Sommerfeld-Watson transform}
\end{equation}
where $\mathcal{H}$ denotes the clockwise Hankel contour shown in Figure \ref{hankel contour}.
The equality \eqref{Amplitude before SW} is verified simply by closing this contour around the poles of $\sin ( N \pi)$, at $N = -2, -1, 0, \dots $. Note that since $P_N(z)$ vanishes exactly at integer values of $N< -2$, the sum of residues at the poles of $\sin ( N \pi)$ starts at $N=-2$. 

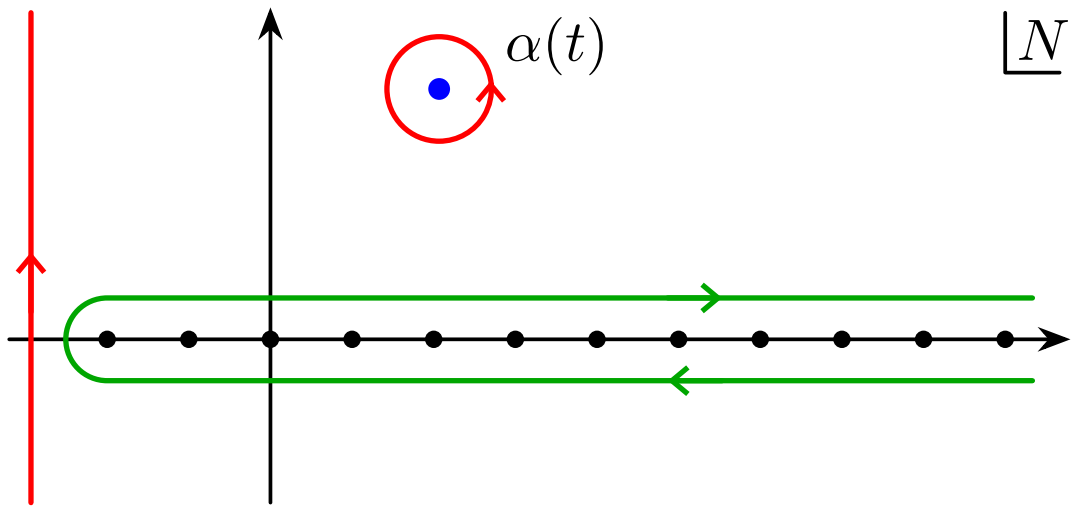
\begin{figure}[t]
    \centering
    \begin{tikzpicture}[x=0.72cm,y=0.72cm, line cap=round,line join=round, >=Stealth]

  \newcommand{\cerchio}[2]{%
    \draw[red,line width=\spesslineecolorate]
      ([shift={(#1,#2)}]0:0.48) arc[start angle=0,end angle=365,radius=0.48];
    \draw[red,line width=\spesslineecolorate,-{Straight Barb[length=3pt,width=5pt,line width=\spesslineecolorate]}] ([shift={(#1,#2)}]9:0.48);
    \fill[blue] (#1,#2) circle (\Rbluedot);
  }
  \def\spesslineenere{0.7pt} 
  \def\spesslineecolorate{1pt} 
  \def\Rbluedot{0.1} 
  \def\Rblackdot{0.08} 

  \draw[black,line width=\spesslineenere,->] (-2.4, 0) -- (7.35,0);
  \draw[black,line width=\spesslineenere,->] (0,-1.5) -- (0,3.05);

  \draw[red,line width=\spesslineecolorate] (-2.2,-1.5) -- (-2.2,3.0);
  \draw[red,line width=\spesslineecolorate,-{Straight Barb[length=3pt,width=5pt,line width=1.0pt]}] (-2.2,0.25) -- (-2.2,0.8);

  \draw[green!65!black, line width=\spesslineecolorate]
    (7.0,0.38) -- (-1.5,0.38)
    arc[start angle=90, end angle=270, radius=0.38]
    -- (7.0,-0.38);

  \draw[green!65!black, line width=\spesslineecolorate, -{Straight Barb[length=3pt,width=5pt,line width=\spesslineecolorate]}] (3.65,0.38) -- (4.15,0.38);
  \draw[green!65!black, line width=\spesslineecolorate, -{Straight Barb[length=3pt,width=5pt,line width=\spesslineecolorate]}] (4.15,-0.38) -- (3.65,-0.38);

  \foreach \x in {-1.5 , -0.75,0,0.75,1.5,2.25,3,3.75,4.5,5.25,6,6.75}
    \fill[black] (\x,0) circle (\Rblackdot);

  \cerchio{1.55}{2.3}

  \node[black,font=\bfseries\large] at ([shift={(1.55,2.3)}]20:1.15) {\small$\alpha(t)$};
  \node[black,font=\bfseries\large] at (7.1,2.75) {\small$N$};

  \draw[black,line width=0.7pt] (6.75,3) -- (6.75,2.45) -- (7.25,2.45);
\end{tikzpicture}
\par\vspace{1em}
\caption{Integration contours in the $N$-plane. The Hankel contour $\mathcal{H}$ (green) encircles integers $N$ that reproduce the sum in \eqref{Amplitude before SW}. Then, the contour is deformed to the vertical red line and the residue at the Regge pole $\alpha(t)$.}
\label{Contour deformation}
\par\vspace*{1.5em}
\end{figure}

The next step is to deform the Hankel contour. We can open up the Hankel contour along a vertical line, modulo the contributions of any singularities we cross while doing so, as the integral converges along $\Im(N) \rightarrow \pm \infty$.\footnote{For $\Im(N) \rightarrow + \infty$, it decreases exponentially and for $\Im (N) \rightarrow - \infty$, it decreases as a power law.} By continuously displacing it to the left in the complex $N$-plane (see Figure \ref{Contour deformation}), we cross the singularity of $a(N,p^2)$, namely the Regge pole responsible for the high-energy behavior of the amplitude.
After the deformation, the amplitude reads 
\begin{multline}
    \mathcal{A} \propto  -   \frac{1}{\as}\frac{V_{p}}{\sinh \eta} \int_{-\infty}^{\infty} \frac{d^{d_\perp}p}{(2 \pi )^{d_\perp}} e^{i p \cdot x}\frac{P_{N= -\frac{\as p^2}{2}} (z)}{\sin{(-\frac{\as p^2}{2} \pi)}} \\ + \frac{i}{2} \frac{V_{p}}{\sinh \eta} \int_{-\infty}^{\infty}  \frac{d^{d_\perp}p}{(2 \pi )^{d_\perp}} \int_{c - i \infty}^{c +i\infty} dN e^{i p \cdot x} \frac{P_N (z)}{\sin{(N \pi)}}\frac{1}{ \pi \alpha'(p^2+ 2N/\alpha')}.
    \label{Sommerfeld-Watson transform deformed contour}
\end{multline}
The first term on the right-hand side of \eqref{Sommerfeld-Watson transform deformed contour} corresponds to the contribution of the residue at the pole $N = - \as p^2/2$. The second term is referred to as the background integral in the context of Regge theory, and we take its vertical contour to be to the left Re$(N)= c <-2 $ of the poles corresponding to the exchanges of closed strings.  The situation here is closely analogous to that in Mandelstam's extension of the Regge formula \cite{MANDELSTAM1962254, Collins:1977jy, Eckner_2025}, where the background integral is made arbitrarily small by displacing its contour to the left in the complex $J$-plane. The background integral \eqref{Sommerfeld-Watson transform deformed contour} in our context is even simpler: $P_N(z)$ has no singularities in $N$ and the poles of the Sommerfeld-Watson kernel are canceled by the zeros of $P_N(z)$. Hence, we can make our background integral arbitrarily small, or at least smaller than any power of $1/z$, by taking $c \to -\infty$.

\subsubsection*{Large boost expansion of the annulus amplitude}

The final step in obtaining the representation of the annulus amplitude in the large boost limit is to perform the integral over the transverse momenta in the first term on the right-hand side of \eqref{Sommerfeld-Watson transform deformed contour}, having suppressed the second term. We immediately see that the integrand is singular when $p^2= 2\bZ$. To handle these singularities, we apply the $i\varepsilon$-prescription prior to deforming the contour. In this way, the residues in \eqref{Sommerfeld-Watson transform deformed contour} should then be evaluated at $N = -\frac{\as p^2}{2} + i \varepsilon$. We evaluate the integral over the transverse momenta term by term in $l$.

We sketch the argument here, and provide the explicit steps in Appendix \ref{Further developments for the Sommerfeld-Watson transform of the annulus amplitude}. For each $l$, there are $2l$ terms given by the sum over $n$. However, these terms can be paired to produce $l$ terms, each accompanied by a trigonometric or exponential prefactor. These prefactors divided by $\sin{\pi (- p^2 \as / 2 + i \varepsilon)}$ can be expressed as a geometric sum, by means of the $i\varepsilon$-prescription. The geometric sum simplifies the integral significantly, which becomes a simple Gaussian integral for each pair of $n$. Computing these integrals for each $l$, the final representation of the amplitude reads
\begin{multline}
    \mathcal{A} \simeq \frac{1}{\as \mathcal{N}_2 \mathcal{N}_1}\frac{1}{(4\pi )^\frac{d_\perp}{2}} \frac{V_{p}}{\sinh \eta} \sum_{l=1}^\infty \frac{i}{l } \, e^{\frac{2 \eta}{ l} } \\ \times \left[\sum_{a=1}^{l} \sum_{m=0}^\infty \left( \frac{2l \as^{-1}}{\eta + i \pi ( lm+a)}\right)^{\frac{d_\perp}{2}} e^{-\frac{lx^2}{2\as (\eta + i \pi ( lm + a)) }} e^{i \theta_a} g_{l}(\theta_a) \right],
    \label{General formula for the annulus amplitude}
\end{multline}
where $\theta_a = \frac{2 \pi }{l}(a-l)$ and
\be
g_{l}(\theta_a) =\prod_{k=1}^\infty \left(\frac{1}{1- z^{-k/l}e^{-i\theta_a k}}\right)^{22}\frac{1}{1- z^{-k/l-1}e^{-i\theta_a k}} \prod_{\substack{k=1 \\ k \neq l}}^\infty\frac{1}{1- z^{1-k/l}e^{-i\theta_a k}}.
\ee
The key advantage of the ``large boost'' expansion \eqref{General formula for the annulus amplitude} of the annulus amplitude is that each term in this expansion can be associated with a corresponding vertex operator, as we demonstrate in Section \ref{sec: subleading}. At leading order, associated with the $l=1$ term\footnote{To see this, note that $\frac{e^{2\eta/l}}{\sinh \eta}\,|g_l(\theta_a)| \simeq 2\, \exp \! \left[ \left(\frac{2}{l}-l\right)\eta \right] $ at large $\eta$.}, the corresponding vertex operator is the known Pomeron operator, which captures the contribution from the infinite tower of states along the leading Regge trajectory. Subleading vertex operators at large $\eta$ corresponding to subleading terms $l \geq 2$ in the amplitude expansion can also be systematically constructed. These operators, which we identify as \textit{subleading Reggeon vertex operators}, generalize the Pomeron operator. 

The representation of the annulus amplitude in terms of Pomeron operators in the high-energy regime has been derived previously \cite{fotopoulos_pomerons_2011}. Our proposal is that the expansion \eqref{General formula for the annulus amplitude} at large boost provides an extension of this representation to include the effects of subleading Reggeons. The exponent in \eqref{General formula for the annulus amplitude} agrees with the on-shell action \eqref{eq: instanton action} of the worldsheet instantons that we found in Section \ref{subsec: worldsheet instantons}. This provides a semiclassical interpretation of the subleading Reggeons: the $l$-th term of \eqref{General formula for the annulus amplitude} arises from the $l$-th instanton with $\eta$ shifted by the Lorentzian evolution. In terms of momentum $q$ transverse to both D-branes, the Fourier transform of
\be
\exp\!\left[ -\frac{l x^2}{2\as (\eta + i \pi (l m + a))} \right]
\ee
gives
\be
\exp \!\left[ \frac{\as}{2l} (\eta + i \pi (l m +a)) t \right],
\ee
where $t=-q^2$. Since we have $\eta \sim \log s$ at large boost, this yields the Regge behavior $s^{\as t/(2 l)}$.

As a consistency check, we can compute the imaginary part of the amplitude for the leading contribution $l=1$. At leading order at large $\eta$, we have
\begin{align}
    \text{Im } \mathcal{A}^{(l=1)} &= \frac{1}{\as}\frac{1}{(4\pi )^\frac{d_\perp}{2}} \frac{V_{p}}{\sinh \eta} e^{2 \eta}  \sum_{m=0}^\infty \left( \frac{2}{\as\sqrt{\eta^2 + \pi^2 ( m+1)^2}}\right)^{\frac{d_\perp}{2}} e^{-\frac{\eta x^2}{2 \as (\eta^2 + \pi^2(m+1)^2) }} \\
    & \overset{\eta \rightarrow \infty}{\simeq}  \frac{e^\eta}{\as}\frac{V_p}{(4\pi )^\frac{d_\perp}{2}}\left( \frac{2}{\as \eta}\right)^{\frac{d_\perp}{2}} e^{-\frac{ x^2}{2 \as\eta  }},
\end{align}
in agreement with result \cite{Bachas_1996} of Bachas.

\section{Subleading Reggeon vertex operators}
\label{sec: subleading}

In this section, we find that each term in the large boost expansion of the annulus amplitude can be associated with a worldsheet vertex operator, labeled by an analytically continued level $N$, that satisfies the physical state conditions. We refer to these operators as \textit{Reggeon vertex operators}, and we describe their construction via the DDF formalism. These operators generalize the Pomeron vertex operator \cite{brower_pomeron_2007} and describe the exchange of Regge trajectories rather than of individual closed string states.

\subsection{Boost charge and oscillator content}

For convenience, we rewrite the expression \eqref{PN(z)} for the analytic continuation of $P_N(z)$:
\begin{multline}
    P_N(z) = \sum_{l=1}^\infty \sum_{n=-l}^{l-1} \frac{1}{2l} z^{\frac{N+2}{2l}} e^{-i\pi n (N+2)/l} \\ \times  \prod_{k=1}^\infty \left(\frac{1}{1-z^{-k/l}e^{2\pi i n k /l}} \right)^{22}\frac{1}{1-z^{-1-k/l}e^{2\pi i n k /l}}\prod_{\substack{k=1 \\ k \neq l}}^\infty \frac{1}{1-z^{1-k/l}e^{2\pi i n k /l}}.
    \label{PN(z) 2}
\end{multline}
For each $l$, this expression can be decomposed into two pieces. The prefactor in the first line of \eqref{PN(z) 2} will be associated with a vertex operator built only from the oscillators, constructed via the DDF formalism, of mode number $l$ along the $X^+$ direction, along which we boost. We refer to this operator as a \textit{bare} Reggeon operator. The products in the second line of \eqref{PN(z) 2} encode other oscillators that can ``dress'' the bare Reggeon operator, and we refer to these operators as \textit{dressed} Reggeon operators.

At large $z$, or equivalently at large boost rapidity $\eta$, the leading term is given by the largest power of $\sqrt{z}= e^{\eta}$, namely $l=1$. We interpret the parameter $\sqrt{z}$ as a fugacity that carries one unit of charge under the Lorentz boost in the direction $X^{+}$. We refer to this charge as the \textit{boost charge}. Then, for each $l$ in $P_N(z)$, the total boost charge $Q_l$ is given by the total power of $\sqrt{z}$. These charges allow us to associate a vertex operator with the corresponding charge to each term in the expansion.

The bare Reggeon operators with different $l$ carry different boost charges, with the $l=1$ operator carrying the largest charge. These bare operators are associated with positive powers of $\sqrt{z}$ in \eqref{PN(z) 2} and, correspondingly, these vertex operators are built from oscillators along the $X^+$ direction. Following this logic, oscillators along the $X^-$ direction carry negative boost charge. Oscillators along the transverse directions $X^i$, with $i=1,\dots,d-2$, are not charged under boosts.

Hence we define, for each $l$, its corresponding boost charges as 
\begin{equation}
Q_l := 2 N_l^+ + 2\sum_{k\neq l} N_k^+ - 2\sum_{k=1}^\infty N_k^-
\label{charge}
\end{equation}
where $N_l^+$ is the occupation number of the bare Reggeon operator with mode number $l$, and similarly, $N_k^-$  and $N_k^+$ are the occupation numbers of dressed Reggeon operators in the $X^-$ and $X^+$ direction with mode number $k$. The total boost charge $Q_l$ must be equivalent to the total power of $\sqrt{z}$ in \eqref{PN(z) 2}.
Moreover, the left- and right-moving levels $N' = \bar{N}'$ are related to the integer $N$ in \eqref{PN(z) 2}, subsequently treated as a complex parameter, as
\begin{equation}
    N = N' + \bar N' - 2
\end{equation}
with
\be \label{level occupation}
N' = l N_l^+ + \sum_{k\neq l} k N_k^+ + \sum_{k=1}^\infty \left( k N_k^- + \sum_i k N_k^i \right),
\ee
where $N_k^i$ are the occupation numbers of the transverse oscillators. These relations fix $N_l^+$ in terms of $N$ and the occupation numbers of the dressing oscillators.

As mentioned above, the bare Reggeon operators are built only from the oscillators, constructed via the DDF formalism, of mode number $l$ along the $X^+$ direction that carry positive boost charges. The dressing of these operators, as we will see below, correspond to oscillator excitations in the $X^+$, $X^-$, and $X^i$ directions:
\ie \label{pieces prod}
    \prod_{k=1}^\infty \left( \frac{1}{1-z^{-k/l}e^{2\pi i n k /l}} \right)^{22} \quad &\Rightarrow \quad \text{Oscillators along } X^i, \\
    \prod_{k=1}^\infty\frac{1}{1-z^{-1-k/l}e^{2\pi i n k /l}} \quad &\Rightarrow \quad \text{Oscillators along } X^-, \\
    \prod_{\substack{k=1 \\ k\not= l}}^\infty \frac{1}{1-z^{1-k/l}e^{2\pi i n k /l}} \quad &\Rightarrow \quad \text{Oscillators along } X^+,
\fe
seen as pieces of the spectrum in \eqref{PN(z) 2}, where $i$ runs over the 22 transverse directions kept in the DDF construction.

\subsection{DDF formalism}

Here, we construct the operators responsible for the asymptotic behavior of the amplitude using the Del Giudice-Di Vecchia-Fubini (DDF) formalism \cite{DelGiudice:1971yjh}. This is so that Reggeon vertex operators satisfy the worldsheet physical state conditions, i.e.\ be primary operators and with conformal dimension $(1,1)$. This, however, does not imply that Reggeon operators represent asymptotic particle states in the spectrum.

We define DDF operators as
\begin{equation} \label{DDF op}
      :  A^\mu _{-m} e^{i\tilde{p} \cdot X}: = \oint \frac{dz}{2\pi }:  \partial X^\mu(z) e^{-imq \cdot X(z)}::e^{i\tilde{p}\cdot X(0)}:,
\end{equation}
with $m$ integer and where $\mu$ ranges over the 24 directions transverse to $q$. Here, $-mq$ is the null momentum of the photon vertex operator $\pa X^\mu e^{-i m q \cdot X}$, so the oscillator $A_{-m}^\mu$ raises the level by $m$ and shifts the momentum by $-mq$. Since $A_{-m}^\mu$ commutes with the Virasoro generators for $q \cdot \tilde{p} = 2/\as$, it generates physical states when acting on the tachyon $e^{i\tilde{p} \cdot X}$.

Our bare Reggeon operators are constructed from DDF operators in the $X^+$ direction, and, in general, one may choose to work with light-cone coordinates and construct DDF operators in the other $d-2$ directions. In our case, we keep the operators in the light-cone directions in order to account for the bare and dressed Reggeon operators of \eqref{pieces prod}. We can achieve this by removing two directions out of $i=1,2, \dots, d-2$, by choosing a momentum $q$ for the photon in the DDF construction so that the $\mu=\pm$ are transverse to $q$. (This choice is consistent \eqref{PN(z) 2}, which involves $22$ powers associated with the directions transverse to the light-cone directions.) Namely, to keep both $A_{-l}^\pm$ in the set of DDF operators, we choose $q^\pm =0$. In addition, since we are building operators that are exchanged between the two D-branes, their momentum $p=\tilde{p}-N'q$ should be transversal to both D-branes. So we choose $q, \tilde{p} \in \bC^{d-p-2}$ with $q^2 = 0$ and $q \cdot \tilde{p}=2/\as$. The need for momentum $q$ to be complex comes from the fact that $q$ is associated with a photon, i.e.\ it should satisfy $q^2=0$.

\subsection{Construction of Reggeon vertex operators}
 
Having established the necessary tools, we now turn to the construction of the Reggeon vertex operators. 
 
\subsubsection*{Bare Reggeon vertex operators}

Let us start with the contruction of the bare Reggeon operators. At each fixed $l$, we can associate the factor on the first line of \eqref{PN(z) 2} (without the product factors on the second line) with an operator built only from DDF operators $A_{-l}^{+} $ and $\bar A_{-l}^{+}$.\footnote{Note that, for $l\geq 2$, this is not the leading contribution at $z\gg 1$: the product factors with $k<l$ in \eqref{PN(z) 2} are understood after analytic continuation to $|z|>1$, and the leading term of the $l$-th sector therefore has the effective charge $\frac{N+2}{l}-(l-1)$. Our match of \eqref{PN(z) 2} with the boost charge of the dressed Reggeon operators below concerns the charges read from the products in \eqref{PN(z) 2} prior to this analytic continuation. \label{foot}}
The mode numbers are the same for the left- and right-moving sectors due to boundary conditions. For these operators, the total boost charge $Q_l$ and the level $N'$ are given by $ Q_l = 2 N_l^+ $ and $N' = l N_l^+$. One can check that $Q_l$ is equivalent to the power of $\sqrt{z}$ in \eqref{PN(z) 2}, namely
\be
Q_l = \frac{N+2}{l}.
\ee
Hence, we can write the bare Reggeon operator corresponding to the leading contribution in the $l$-th sector as
\begin{equation}
     :(A_{-l}^{+} \bar A_{-\bar l}^{+})^{Q_l/2} \, e^{i\tilde{p}\cdot X}:.
     \label{Background reggeons}
\end{equation}
For computations, it is useful to have an expression for the operators \eqref{Background reggeons} in terms of worldsheet fields. Starting from the general formula for DDF operators in \cite{gross_chaotic_2021}, we can easily extract\footnote{Unlike in \cite{gross_chaotic_2021}, we also included the $a=0$ piece corresponding to no pairwise contraction.} 
\begin{equation}
    : (\lambda_m \cdot A_{-m})^N e^{i \tilde{p}\cdot X}: =  \sum_{a=0}^{\lfloor{N/2} \rfloor} \binom{N}{2a} \frac{(2a)!}{2^a a!}\left( \zeta_m \cdot \zeta_m \, \mathbb{S}_{m,m}\right) ^a ( \zeta_m \cdot P_m)^{N-2a} e^{i p \cdot X} ,
    \label{general formula for DDF background operators}
\end{equation}
where $ p = \tilde{p} - Nmq.$ The polarizaton is given by  $\zeta_\mu = \lambda_\mu - (\lambda \cdot p) q_\mu $ and
\begin{align}
    \zeta_m \cdot P_{m} &= \sum_{m'=1}^{m} \frac{i}{(m'-1)!}\, \zeta \cdot \partial^{m'} X\, S_{m-m'} \left(-
\frac{i m}{r!}\, q \cdot \partial^{r} X \right) , \\
        \mathbb{S}_{m_1,m_2} &=\sum_{m=1}^{m_1} m\, S_{m_1-m} \left(-
\frac{i m_1}{r!}\, q \cdot \partial^{r} X(0)\right) S_{m_2+m} \left(-
\frac{i m_2}{r!}\, q \cdot \partial^{r} X(0) \right),
\end{align}
where $S_m$ is a Schur polynomial defined as 
\begin{equation}
    S_m \left(-
\frac{i m_1}{r!}\, q \cdot \partial^{r} X\right) = \oint _0 \frac{dw}{2 \pi i }\frac{1}{w^{m+1}} \exp{\left( - i m_1 q \cdot \sum_{s=1}^m \frac{w^s}{s!} \partial^s X(0)\right)}.
\end{equation}
Note that the Schur polynomial depends on $m$ variables, and hence the above notation should be understood as 
\begin{equation}
     S_m \left(-
\frac{i m_1}{r!}\, q \cdot \partial^{r} X\right)  \equiv   S_m \left(-
i m_1\, q \cdot \partial X, -
\frac{i m_1}{2!}\, q \cdot \partial^{2} X, \dots , -
\frac{i m_1}{m!}\, q \cdot \partial^{m} X\right) .
\end{equation}
The binomial coefficient in \eqref{general formula for DDF background operators} gives the number of ways in which one can choose to contract operators. It is multiplied by the number of contractions $(2a)!$. From these we should remove $1/2^a$ to avoid double counting of contractions such as $(i,j)=(j,i)$, and the factor $1/a!$ to count only one order for contractions such as $(1,2)(3,4)=(3,4)(1,2)$. Now, since $\zeta_m \cdot \zeta_m =0$, for $A_{-m}^+$, only the piece $a=0$ survives, which is exactly the one corresponding to zero contractions:
\begin{equation}
    : (A_{-m}^+)^{N} e^{i \tilde{p}\cdot X}: \, = \, ( P^+_l)^{N} e^{i p \cdot X} , \qquad p = \tilde{p} - Nmq.
\end{equation}
All in all, after including also the anti-holomorphic sector, we can write the bare Reggeon vertex operators as
\begin{multline}
     : ( A_{-l}^+ \, \bar  A_{-l}^+)^{Q_l/2} e^{i \tilde{p}\cdot X}: =  ( P^+_l \, \bar P^+_l)^{Q_l/2} e^{i p \cdot X} =   \bigg[\sum_{m, \bar m =1}^l \frac{1}{(m-1)!(\bar m -1) !} \cdot \\ i\partial^m X^+ S_{l-m}\left(-\frac{il}{r!} q \cdot \partial^r X \right) i \bar\partial^{\bar m} X^+ S_{l-\bar m}\left(-\frac{il}{r!} q \cdot \bar \partial^r X \right)\bigg]^{\frac{Q_l}{2}}e^{i p \cdot X}.
\end{multline}
For instance, the first two operators are
\ie
: ( A_{-1}^+ \, \bar  A_{-1}^+)^{Q_1/2} e^{i \tilde{p}\cdot X}: &= (i \partial X^+ \, i \bar \partial X^+ )^{Q_1/2}e^{i p \cdot X}, \\
: ( A_{-2}^+ \, \bar  A_{-2}^+)^{Q_2/2} e^{i \tilde{p}\cdot X}: &= \left(( 2 \partial X^+ q \cdot \partial X + i \partial^2 X^+)( 2 \bar \partial X^+ q \cdot\bar  \partial X + i \bar \partial^2 X^+)\right)^{Q_2/2} e^{i p \cdot X},
\fe
where $Q_l = (N+2)/l$, and likewise for subleading ones $l \geq 3$.

\subsubsection*{Dressed Reggeon vertex operators}

The effect of the dressings \eqref{pieces prod} is to shift the boost charge of the bare Reggeon operators. Indeed, if we include DDF operators in $X^-$,  in $X^i$, and DDF operators in $X^+$ with mode numbers $k$ and also the same configuration for the anti-holomorphic sector, we obtain from \eqref{charge} and \eqref{level occupation} the total boost charge
\be \label{dressed charge}
Q_l =  \frac{N+2}{l} - 2 \sum_{k\neq l}^\infty \left( \frac{k}{l}-1\right) N_k^+ - 2\sum_{k=1}^\infty \left[ \left( \frac{k}{l}+1\right) N_k^- + \frac{k}{l} N_k^i \right].
\ee
This reproduces the powers of $\sqrt{z}$ that appear in \eqref{PN(z) 2} at given $l$. The first term is the charge $(N+2)/l$ of the bare Reggeon operator and the other terms are are the charges carried by the dressing. While the transverse oscillators are charge-neutral, they appear in \eqref{dressed charge} because they lower $N_l^+$ at fixed $N$. For instance, the bare Reggeon operator dressed by transverse oscillators
\begin{equation}
   :( A_{-l}^+  \bar A_{-l}^+)^{N_l^+} (A_{-k}^i \bar A_{-k}^i )^{N_k^i} e^{i \tilde{p} \cdot X}:,
\end{equation}
since $N_l^+ = \frac{N+2}{2 l} - \frac{k}{l} N_k^i$, has total boost charge
\begin{equation}
    Q_l = \frac{N+2}{l} - \frac{2k}{l} \sum_i N_k^i.
\end{equation}
\subsubsection*{Effective Reggeon vertex operators and intercept shift}
As mentioned in Footnote \ref{foot}, for $l\geq 2$, the bare Reggeon vertex operator does not produce the correct leading large $z$ behavior. This is because of the product term $\prod_{\substack{k=1 \\ k\not= l}}^\infty \frac{1}{1-z^{1-k/l}e^{2\pi i n k /l}}$ in \eqref{PN(z) 2}, which produces a shift of the power of $z$ by $-\sum_{k=1}^{l-1} 1-\frac{k}{l}=-(l-1)$. Hence the effective leading charge in the $|z|\gg 1$ limit is
\begin{align}
 Q_l^{\rm eff} = \frac{N+2}{l} - (l-1)\,.\label{eq:efQln}
\end{align}
This suggests that the effective Reggeon vertex operator controlling the large $|z|$ behavior is the bare Reggeon vertex operator dressed by ``inverse'' DDF operators of the form
\begin{align}
:\left(\prod_{k=1}^{l-1}A_{-k}^{+}\bar{A}_{-k}^{+}\right)^{-1} ( A_{-l}^+ \, \bar  A_{-l}^+)^{Q_l/2} e^{i \tilde{p}\cdot X}:
\end{align}
The negative powers of DDF operators are, however, only formal as written.
It would be interesting to determine whether this expression admits a
precise definition

Evaluating $N$ in \eqref{eq:efQln} at the pole, $N=-\alpha'p^2/2$, and rewriting it in terms of the standard Mandelstam variable $t=-p^2$, this predicts the Regge trajectory with a shifted intercept
\begin{align}\label{eq:alphaeff}
\alpha^{\rm eff}(t)=\frac{2+\alpha't/2}{l}-(l-1)\,.
\end{align}
We will discuss its physical implication in Section \ref{subsec:sister}.
\section{Application to string-brane scattering}\label{sec:stringbrane}

In this section, we apply the Reggeon vertex operators of Section \ref{sec: subleading} to the scattering of closed strings off a boosted D-brane. We find that the Regge behavior of the disk two-point amplitude is captured solely by the Pomeron vertex operator $l=1$. In Section \ref{sec: general}, we discuss the amplitudes for which we expect subleading Reggeons to appear, based on the observation that the worldsheet instantons of Section \ref{subsec: worldsheet instantons} with $l\geq2$ are $l$-sheeted covers.

\subsection{Disk two-point amplitude}

Consider the scattering of closed string tachyons off a boosted D-brane. We parametrize the amplitude in the upper half-plane and compute the expectation value of string vertex operators through the doubling trick. Using the correlator 
\begin{equation}
     \braket{X^\mu(z_1, \bar{z}_1)X^\nu(z_2, \bar{z}_2)}_{B} =
     -\alpha'g^{\mu \nu } \ln{|z_1 -z_2|} -\alpha'\Omega^{\mu \nu} \ln{|z_1 -\bar{z}_2|},
     \label{bdy correlator}
\end{equation}
where 
$g_{-+}= g_{+-}= -1$ and $g_{ij}= \delta _{ij}$  and
\begin{equation}
    \Omega^{\mu \nu} = \text{diag}\left(-e^{-2 \eta }, \mathbf{1},-\mathbf{1}, -   e^{2 \eta }\right),
\end{equation}
 the two-point function of the bulk exponentials reads
\begin{multline}
     \left\langle  :e^{ik_1 \cdot X(z_1, \bar{z}_1)}: :e^{ik_2 \cdot X(z_2, \cdot \bar{z}_2)}:\right \rangle  _{B} =  \\|z_1 - \bar z_1 |^{\frac{\alpha'}{2}k_1\cdot \Omega \cdot k_1 } |z_2 - \bar z_2 |^{\frac{\alpha'}{2}k_2 \cdot \Omega  \cdot k_2 }  |z_1 - \bar z_2 |^{\alpha'k_1 \cdot\Omega \cdot k_2 } |z_1 -  z_2 |^{\alpha'k_1 \cdot  k_2 } .
    \label{disk Correlator vertex operator closed string}
\end{multline}
Fixing the position of the brane at the origin, and defining $p:= k_1 + k_2$, the zero-modes contribution is given by
\begin{equation}
    \int d^dx\, e^{\frac i2\,x_\mu (p^\mu +(\Omega p)^\mu )} \simeq \delta^{p}(p^N) \delta( p^+ + e^{-2 \eta }p^-),
\end{equation}
up to a momentum independent normalization. 
By choosing the position of the  operators at $  z_1 = i, \, \bar z_1 = -i,  \, z_2 = iy, \bar z_2 = -iy$ and including the contribution from ghosts, up to an overall constant, we obtain 
\begin{equation}
   \mathcal{ A} \sim \int_0^1 dy \, 2^{\frac{\alpha'}{2}k_1 \cdot \Omega \cdot k_1 } (2y)^{\frac{\alpha'}{2}k_2 \cdot \Omega  \cdot k_2 } (1+y)^{\alpha'k_1 \cdot \Omega \cdot  k_2 +1} (1-y)^{\alpha'k_1 \cdot k_2  +1},
   \label{disk amplitude param UHP}
\end{equation}
or equivalently on the disk
\begin{equation}
    \mathcal{A} \sim \int_0^1 dr (1-r^2)^{\frac{\as}{2}k_2 \cdot \Omega \cdot k_2} r^{\as k_1 \cdot  k_2 +1} = B\left(1+\frac{\as}{2}k_2 \cdot \Omega \cdot k_2, 1+ \frac{\as}{2} k_1  \cdot k_2 \right).
     \label{disk amplitude param disk}
\end{equation}

\subsubsection*{Regge limit}

To study the large boost regime, let us define the following kinematic variables 
\begin{align}
    E_s^2 = - k_1  \cdot \Omega \cdot  k_1 = - k_2  \cdot \Omega  \cdot k_2,  \quad t = - k_1  \cdot k_2 .
    \label{def of Es and t}
\end{align}
Once the zero-modes constraints are imposed, we have $p^2 \geq 0$ so in the physical region we have $t \leq 4 / \as $. 
For $E_s^2 \rightarrow \infty$ and $t$ fixed, the amplitude localizes in the moduli space in the region $r \ll 1$. Therefore, we can extend the region of integration and explicitly compute the integral in the unphysical region $E_s^2 < 0$, 
\begin{equation}
     \mathcal{A}(E_s^2 \pm i \varepsilon,t) \sim \int_0^\infty dx\,  e^{\frac{\as E^2_s}{2}x}x^{-\frac{\as t }{2}} = \left(\frac{\as E^2_s}{2}\right)^{-1+ \frac{\as t }{2} } e^{\mp i \pi \left( -1+ \frac{\as t }{2} \right)} \Gamma\left( 1- \frac{\as t }{2} \right),
    \label{Leading Regge behavior amplitude}
\end{equation}
and analytically continue to $E_s^2 \rightarrow \infty$.\footnote{The expression is valid for any $E_s^2$ except on the real axis. If we take it large and almost real, the
amplitude has a different Regge phase depending on whether we go slightly above $(+i\varepsilon)$ or below $(-i\varepsilon)$ the real axis for analytic continuation in the physical region.} In fact, the amplitude \eqref{disk amplitude param disk} is a ratio of gamma functions, and its full large $E_s^2$ expansion is given by \eqref{Leading Regge behavior amplitude} times a power series in $1/E_s^2$.

\subsection{Pomeron and Regge behavior}

In this subsection, we recover the Regge behavior in \eqref{Leading Regge behavior amplitude} via the Sommerfeld-Watson transform of the disk two-point amplitude. We then show that the Regge behavior of the amplitude is captured by the Pomeron vertex operator alone. We point out that the subleading Reggeons are absent for the disk two-point amplitude.

Following \cite{Gaiotto_2004, Bergman_2004}, we work with a different parametrization of the moduli space of the amplitude \eqref{disk amplitude param UHP}. We fix the position of both vertex operators and integrate over the radius of the disk, which is represented as the complex domain $\mathcal{H}_\rho= \{ w \in \mathbb{C}\,  |\,  |w|  \geq \rho \}$. That is, we represent the disk as the complete complex plane, but cut a hole of radius $\rho$ from it.
Using the map
\begin{equation}
    f(w) = i\frac{w- \rho }{w + \rho },
    \label{Map new parametrisation}
\end{equation} 
we set the position of the vertex operators at $w_2 = 1$ and $w_1 = \infty$. Since $f(w_2) = i \frac{1-\rho}{1+\rho}$, we can write the only real modulus left in the UHP as $y = \frac{1-\rho}{1+\rho} $. Since we have fixed the position of the two vertex operators, instead of using the doubling trick, we represent the effect of the boundary at $|w|= \rho$ by inserting a boundary state $\ket{B}_{|w|= \rho}$, where
\begin{equation}
    \ket{B}_{|w|= \rho} = \rho ^{L_0+ \bar L_0 - 2} \ket{B}_{|w|= 1},
\end{equation}
and
\begin{equation}
    L_0 = \bar L_0 = \frac{\as p^2}{4}+N , \qquad N= \bar N.
\end{equation} 

Let us write \eqref{disk amplitude param UHP} in terms of $\rho$, given by
\begin{equation}
    \mathcal{A} \sim \int_0^1 d \rho (1- \rho ^2) ^{- \frac{\as E_s^2}{2}} \rho^{-\as t + 1}.
    \label{amplitude with the new parametrisation}
\end{equation}
Expanding around $\rho =0 $, the integrand becomes
\begin{align}
     &\rho^{-\as t + 1}\left( 1+ \frac{\as E_s^2 }{2} \rho ^2 + \frac{\as E_s^2}{8}( 2+ \as E_s^2) \rho ^4 + \cdots \right)  = \sum_{N=0}^\infty a_N\rho ^{N-\as t + 1},
     \label{integrand of the disk amplitude expaneded}
\end{align}
where $a_N( \as E_s^2)=0$ for odd $N$. We interpret this expansion as a sum of the intermediate states contributing to the amplitude.
The general expression for $a_{2N}( \as E_s^2)$ is given by
\begin{equation}
    a_{2N}= \frac{\as E_s^2(\as E_s^2+2)(\as E_s^2+4)\dots(\as E_s^2+ 2N-2)}{2^N N!}= \frac{1}{N!}\left( \frac{\as E_s^2}{2} \right)_N.
    \label{a2N for integers}
\end{equation}
As in the annulus amplitude, we analytically continue in the $N$-complex plane and use the Sommerfeld-Watson transform to isolate the Regge pole that controls the asymptotic behavior.
For this, we need an analytically continued version of \eqref{a2N for integers}. We use the analytic continuation of the Pochhammer symbol in terms of gamma functions, $(x)_n = \Gamma(x+n)/\Gamma(x)$, to write 
\begin{equation}
    a(N,\as E_s^2)=  \frac{1 + e^{-i\pi N}}{2} \frac{\Gamma\left( \frac{\as E_s^2 + N}{2}\right)}{\Gamma\left( \frac{\as E_s^2}{2}\right)\Gamma\left(\frac{N}{2}+1 \right)},
\end{equation}
where the first factor ensures that for odd integers $ a(N,\as E_s^2)$ is zero. Computing the integral over $\rho$ of each term in  \eqref{integrand of the disk amplitude expaneded} (for, at least initially, $\as E_s^2/2 <1$), we obtain 
\begin{equation}
    \mathcal{A} \sim \sum_{N=0}^\infty a_N( \as E_s^2) \frac{1}{N - \as t +2}.
    \label{disk amplitude with series in N}
\end{equation}
The integrand is now defined at complex $N$, and this allows us to perform the Sommerfeld-Watson transform
\begin{equation}
     \mathcal{A} \sim  \frac{i}{2 } \int_{\mathcal{H}} dN \frac{1}{\sin(N\pi)}  \frac{ a(N,\as E_s^2)}{N - \as t +2},
     \label{SW disk amplitude}
\end{equation}
where the Hankel contour is traced in a clockwise direction.

Let us now consider deforming the contour integral, as we have done for the annulus amplitude. We can move the contour to the vertical line at Re$(N)=c$, to the left of the pole at $N= \as t -2 $ corresponding to the Regge pole. In the process, we pick up the residue at this pole and Cauchy's theorem tells us that the amplitude separates into a ``background'' contour integral and the residue at $N= \as t -2 $, as
\begin{equation}
     \mathcal{A} \sim -  \frac{\pi  a(N= \as t -2,\as E_s^2) }{\sin{\left(\pi\left( \as t -2\right)\right)}} 
     + \frac{i}{2 }\int_{c-i \infty}^{c+i \infty} dN\frac{1}{\sin{(N\pi)}}  \frac{ a(N,\as E_s^2)}{N - \as t +2}.
     \label{disk amplitude after sommerfeld watson transform}
\end{equation}
This deformation is done in the region Re$(\as E_s^2/2) <1$, and we analytically continue subsequently in $\as E_s^2$. Upon an analytic continuation of the Regge piece, we find that it gives the asymptotic behavior of the amplitude \eqref{Leading Regge behavior amplitude}. For $E_s^2 \gg 1$, we use the Stirling formula to write the fraction of gamma functions in $ a(N,\as E_s^2)$ as
\begin{equation}
   \frac{ \Gamma\left( \frac{\as E_s^2 + \as t}{2} -1 \right)}{\Gamma\left( \frac{\as E_s^2}{2}\right)} \simeq \left( \frac{\as E_s^2}{2}\right) ^{\frac{\as t }{2}-1}.
\end{equation}
In addition, we have 
\begin{equation}
    \frac{1+ e^{-i \pi \as t}}{\sin(\as t \pi)\Gamma\left( \frac{\as t}{2}\right)} = \frac{1}{\pi} e^{-i \pi \as t /2}\Gamma\left( 1- \frac{\as t}{2} \right).
\end{equation}
All in all, the asymptotic behavior of the amplitude at $E_s^2 \gg 1$ consists of
\begin{equation}
    \mathcal{A} \sim  \left( \frac{\as E_s^2}{2}\right) ^{\frac{\as t }{2}-1}  e^{-i \pi \as t /2 - i \pi }\Gamma\left(1- \frac{\as t}{2} \right),
\end{equation}
times an expansion in $1/E_s^2$, as in \eqref{Leading Regge behavior amplitude}.

\subsubsection*{Pomeron vertex operator}

We will now show that the Regge behavior in the amplitude is captured by the Pomeron vertex operator. As mentioned previously, we can interpret the series in \eqref{integrand of the disk amplitude expaneded} as a sum over intermediate states. Write the amplitude as
\begin{equation}
    \mathcal{A} \sim \int_{0}^1\frac{d\rho}{\rho } \braket{V_1(\infty,\infty) V_2(1,1)(b_0 + \bar b_0)\rho^{L_0+\bar L_0-2}| B}_{|w|= 1}. 
\end{equation}
We insert a complete set of closed string states $\{ \ket{p, N} \}$, and integrate over the modulus $\rho$:
\begin{equation}
    \mathcal{A} \sim \int_{-\infty}^\infty d^dp \sum_{N=0}^\infty \braket{V_1(\infty,\infty) V_2(1,1) | p, N} \frac{1}{\frac{\as p^2}{2}-2+2N} \braket{p, N | B}_{|w|= 1}.
\end{equation}
Here, $N$ represents the level of the closed string state, which differs from the previous discussion where $N$ was the total level.
The reason why we did not use this expression of the amplitude to compute the Sommerfeld-Watson transform is that this would require knowing the expression of the three-point function $\braket{V_1V_2 |p,N}$, which can get complicated for a general closed string state $\ket{p,N}$. 
Nevertheless, at leading order, the contribution from the Regge pole in \eqref{disk amplitude after sommerfeld watson transform} is captured by the insertion of the Pomeron vertex operator:
\begin{multline}
-\frac{\pi\, a\left(-\frac{\as p^2}{2}+2,\as E_s^2\right)}{\sin\left[ \pi \left(-\frac{\as p^2}{2}+2 \right) \right]} \sim  \braket{V_1(\infty,\infty) V_2(1,1) \left(A_{-1}^+\bar A_{-1}^+ \right)^{-\frac{\as p^2}{4}+1}e^{i p \cdot X( 0,0)}}  \\ \times \Pi( \as p^2) \braket{\left(A_{-1}^+\bar A_{-1}^+ \right)^{-\frac{\as p^2}{4}+1}e^{i p \cdot X( 0,0)} }_B
    \label{amplitude as 3pt Pi 1pt}
\end{multline}
Here we traded the state $\ket{ p, N} \braket{p, N  |B}_{|w|= 1}$ with the insertion of the Pomeron operator derived from the annulus amplitude. However, an important distinction should be noted. The presence of two D-branes in the annulus amplitude imposes that the Pomeron has momentum only in the transverse directions $d-2-p$ to both D-branes. Here, there is only one D-brane, hence, the momentum $p$ of the Pomeron operator can have a non-zero $p_-$ component. To properly define a primary operator and compute \eqref{amplitude as 3pt Pi 1pt}, we should introduce a regulator $\varepsilon$.

Let us describe our regularization procedure. Assume that $p_- =\varepsilon$. To construct DDF operators along $X^+$, we have $q_-=0$ and hence $p_- = \tilde{p}_-= \varepsilon$. We get
\ie
     \left(A_{-1}^+ \right)^{-\frac{\as p^2}{4}+1}e^{i p \cdot X}&= \Big( i \partial X^+ - i \tilde{p}^+ q_i \partial X^i \Big)^{-\frac{\as p^2}{4}+1} e^{i p X} \\
     &= \Big (i  \partial X^+  - i \varepsilon q_i \partial X^i\Big)^{-\frac{\as p^2}{4}+1} e^{i p X} \\
     &\equiv \left(i \zeta \cdot  \partial X\right)^{-\frac{\as p^2}{4}+1}e^{i p X} ,
\fe
and similarly for the right-moving part. Here, $\zeta_\mu = \lambda_\mu - ( \lambda \cdot \tilde{p}) q_\mu$. In particular,
\begin{equation}
    \zeta_+ = 1, \qquad \zeta_- = 0, \qquad \zeta_i = - \varepsilon q_i.
\end{equation}
This ensures the primary condition once we send the regulator to zero. We can then compute 
\begin{equation}
     \Big \langle \left(i \zeta \cdot  \partial X \, i \zeta \cdot  \bar \partial X\right)^{-\frac{\as p^2}{4}+1}e^{i p X}\Big \rangle _B   =  \Gamma\left( -\frac{\as p^2}{4}+2\right)  \left( -\frac{\as } {2} \zeta \cdot \Omega \cdot \zeta \right)^ {-\frac{\as p^2}{4}+1} 
\end{equation}
where
\begin{equation}
    \zeta \cdot \Omega \cdot \zeta  = -  e^{2 \eta } +  \varepsilon^2 q_i q_j \Omega^{ij} \underset{\varepsilon\rightarrow 0 } {\rightarrow} -  e^{2 \eta } \approx -E_s^2. 
\end{equation}
Then we have
\begin{equation}
     \Big \langle \left(i \zeta \cdot  \partial X \, i \zeta \cdot  \bar \partial X\right)^{-\frac{\as p^2}{4}+1}e^{i p X}\Big \rangle _B   =  \Gamma\left(  \frac{\as t }{2} \right)  \left( \frac{\as E_s^2} {2}  \right)^ {\frac{\as t}{2}-1} .
\end{equation}
The three-point function is
\begin{equation}
    \braket{V_1(\infty,\infty) V_2(1,1) \left(i \zeta \cdot \partial X^i \zeta \cdot \bar \partial X \right)^{-\frac{\as p^2}{4}+1}e^{i p \cdot X( 0,0)}} \sim \text{const},
\end{equation}
and the Pomeron propagator $\Pi (\as p^2)$ takes the usual form for a string-string amplitude \cite{brower_pomeron_2007}
\begin{equation}
    \Pi (\as p^2) = \frac{1}{2 \pi } \frac{\Gamma\left( -1 + \frac{\as p^2}{4} \right)}{\Gamma\left( 2 - \frac{\as p^2}{4} \right)} e^{i \pi\as  p^2/4 - i \pi } = \frac{1}{2 \pi } \frac{\Gamma\left( 1- \frac{\as t}{2}\right)}{\Gamma\left( \frac{\as t}{2} \right)} e^{-i \pi\as t/2 - i \pi }.
    \label{Pomeron propagator}
\end{equation}
Together, the amplitude
\begin{equation}
    \mathcal{A} \sim  \Pi( \as p^2) \braket{\left(A_{-1}^+\bar A_{-1}^+ \right)^{-\frac{\as p^2}{4}+1}e^{i p \cdot X( 0,0)} }_B
\end{equation}
reproduces the Regge behavior \eqref{Leading Regge behavior amplitude}.

\subsubsection*{Absence of subleading Reggeons}

The next-to-leading order operator is given by 
\begin{equation}
(A_{-2}^+)^{- \frac{\as p^2 }{8} + \frac{1}{2}} e^{i p \cdot X} =  \Big( i \zeta \cdot \partial X \, q \cdot \partial X + i \zeta \cdot \partial ^2 X  \Big)^{- \frac{\as p^2 }{8} + \frac{1}{2}} e^{i p \cdot X},
\end{equation}
and similarly for the anti-holomorphic sector. The expectation value on the disk is given by the contraction of $\partial ^2 X $ with $\bar \partial ^2 X $ since, due to the construction of $q_\mu $ (along Neumann-Neumann directions), the other contractions vanish. Hence,
\ie \label{eq: subleading disk 1-pt}
    \Big \langle \left(i \zeta \cdot  \partial^2 X \, i \zeta \cdot  \bar \partial^2  X\right)^{-\frac{\as p^2}{8}+\frac12}e^{i p X}\Big \rangle _B   &=  \Gamma\left( -\frac{\as p^2}{8}+\frac32 \right) \left(- \as \zeta \cdot \Omega \cdot \zeta  \right) ^{-\frac{\as p^2}{8}+\frac12} \\ &\underset{\varepsilon\rightarrow 0 } {\rightarrow} \Gamma\left( -\frac{\as p^2}{8}+\frac32 \right) \left( \as e^{2 \eta }\right)^{-\frac{\as p^2}{8}+\frac12} \\
    &= \Gamma\left( \frac{\as t}{4} + \frac12 \right) (\as E_s^2)^{\frac{\as t }{4}-\frac12 }.
\fe
While this is non-vanishing, there is no contribution to the disk two-point amplitude \eqref{disk amplitude param disk} scaling as $(\as E_s^2)^{\frac{\as t }{4}-\frac12}$ for $l=2$, nor any analogous term for $l \geq 3$. Our interpretation of the fact that \eqref{eq: subleading disk 1-pt} does not appear in the disk two-point amplitude is that the $l \geq 2$ subleading Reggeons decouple from the two closed string vertex operators.

\section{Subleading Reggeons and higher genus/point amplitudes}
\label{sec: general}
\subsection{Riemann-Hurwitz analysis for subleading Reggeons}
In the above, we found that not all amplitudes involving D-branes in the large boost limit contain contributions consistent with subleading Reggeons. That is, while the annulus amplitude \eqref{General formula for the annulus amplitude} contains the whole tower of subleading Reggeons, the disk two-point amplitude \eqref{disk amplitude param disk} contains only the Pomeron (i.e.\ at large $E_s^2$, the disk two-point amplitude reduces to \eqref{Leading Regge behavior amplitude} times a series in $1/E_s^2$). In which amplitudes should we expect the subleading Reggeons to appear? And, in such amplitudes, which subleading Reggeons should we expect to find?

We propose a simple answer based on the following observation. Our analysis in Section \ref{subsec: worldsheet instantons} suggests that the subleading Reggeons $l \geq 2$ can be described semiclassically as worldsheet instantons that cover a surface of given topology $l$-times. While the cylinder admits such a cover for all $l$, not all surfaces $\Sigma_{g,b,n}$ of genus $g$ with $b$ boundaries and $n$ punctures can be realized as an $l$-sheeted covering worldsheet solution with $l\geq2$. Our proposal is that an $l$-th subleading Reggeon can appear in amplitudes $\cA_{g,b,n}$ only if $\Sigma_{g,b,n}$ admits a solution that covers $\Sigma_{0,b,n}$ $l$ times, in such a way that the boundary on the boosted D-brane winds $l$ times around the corresponding boundary of $\Sigma_{0,b,n}$. Then the $l$-th subleading Reggeon corresponds semiclassically to a $l$-wound closed string that is emitted or absorbed by such a boundary.

Covering solutions without boundaries are well-known from the high energy scattering of closed strings of Gross and Mende \cite{Gross:1987kza,Gross:1987ar}. There, the dominant saddle of the 4-point amplitude at genus $g=l-1$ is given by a $l$-sheeted cover of the sphere, with vertex operators placed at the branch points. The actions of these covering saddles in momentum space are $1/l$ times the genus-0 action accounting for Regge behavior. (This is a feature that we also expect for our worldsheet saddles based on our results in Section \ref{subsec: worldsheet instantons}, Fourier transformed to momentum space.) We now describe an extension of their construction to surfaces with boundaries.

Consider the curve describing a $\bZ_l$-symmetric $l$-covering of the base sphere:
\be \label{covering curve}
y^l = \prod_{i=1}^n (z-z_i)^{L_i} \prod_{a=1}^{b} (z-u_a)^{M_a} \prod_r (z-w_r)^{K_r},
\ee
where $z_i$ are the locations of the $n$ closed-string vertex operators, $u_a$ are the centers of $b$ boundary holes that we cut out from the base sphere, and $w_r$ are the branch points where we do not place any vertex operators or boundaries. The $l$ values of $y$ for each $z$ label the $l$ sheets. Going once around $z_i$ takes us $L_i$ sheets forward, and similarly for $u_a$ and $w_r$. Assuming there are no branch points at $z=\infty$, going around all such points should give a trivial phase: $\sum_i L_i + \sum_a M_a + \sum_r K_r = 0 \pmod l$. 

If $L_i$ and $l$ have a common factor, i.e.\ $\gcd(L_i,l) > 1$, we would return to the initial sheet before visiting all the sheets. This means that the branch point $z_i$ where we've inserted a vertex operator lifts to $\gcd(L_i,l)$ distinct points on the cover. We require that $\gcd(L_i,l) = 1$ to avoid duplicate vertex operators (if not, each preimage of $z_i$ would involve the same vertex operator). Similarly, the hole centered at $u_a$ lifts to $\gcd(M_a,l)$ boundaries on the cover, and each such solution winds $l/\gcd(M_a,l)$-times around the hole. The boundary on the boosted D-brane would therefore wind $l$-times when $\gcd(M_a,l)=1$.\footnote{Unlike for vertex operators, imposing $\gcd(M_a,l)=1$ is not required for consistency. Our proposal requires $\gcd(M_a,l)=1$ only for the the boundary on the boosted D-brane, when describing the $l$-th subleading Reggeon. Imposing $\gcd(M_a,l)=1$ on all boundaries results in the number $b$ of boundaries on the cover being equal to that on the base, which we've restricted to in \eqref{covering curve} but need not be in general. The $b=1$ case we discuss below is not affected by this restriction since that boundary ends on a boosted D-brane.}

The genus $g$ of the cover can then be found from the Riemann-Hurwitz formula:
\be
\chi(\Sigma_{g,b,n}) = l \, \chi(\Sigma_{0,b,n}) - \sum_r (l - \gcd(K_r,l)),
\ee
which relates the Euler characteristic $\chi(\Sigma_{g,b,n}) = 2 - 2 g - b - n$ of the cover with that $\chi(\Sigma_{0,b,n}) = 2 - b - n$ of the base. This formula says that the cover consists of $l$ copies of the base, except that the branch points $w_r$ are to be identified so that it has $\gcd(K_r,l)$ preimages instead of $l$. 

For what genus $g$ does $(b,n) = (1,2)$, i.e.\ the string-brane scattering amplitude $\cA_{g,1,2}$, admit a $l\geq2$ cover? We have $\chi(\Sigma_{0,1,2}) = -1$ and $\chi(\Sigma_{g,1,2}) = -1-2g$, so Riemann-Hurwitz gives
\be
2g = l - 1 + \sum_r (l - \gcd(K_r,l)).
\ee
At $g=0$, there is no solution with $l \geq 2$, since the sum over $r$ is non-negative. This is consistent with the absence of $l\geq2$ subleading Reggeons in the disk two-point amplitude \eqref{disk amplitude param disk}. Geometrically, this happens because there is no $\bZ_l$ rotation of the disk that fixes each of the two vertex operators. More generally, we find that only the subleading Reggeons with $l \leq 2g+1$ can appear in $\cA_{g,1,2}$. For example, the $l=3$ cover
\be \label{eq: l3 cover}
y^3 = (z-z_1)(z-z_2)(z-u)
\ee
and the $l=2$ cover
\be \label{eq: l2 cover}
y^2 = (z-z_1)(z-z_2)(z-u)(z-w)
\ee
both correspond to $g=1$. By contrast, Riemann-Hurwitz allows for an $l$-cover of the annulus amplitude $(g,b,n) = (0,2,0)$, with the curve
\be
y^l = \frac{z - u_1}{z - u_2},
\ee
for any $l$. These covers (and their families related via Lorentzian evolution) are the worldsheet instantons we found in Section \ref{subsec: worldsheet instantons}.

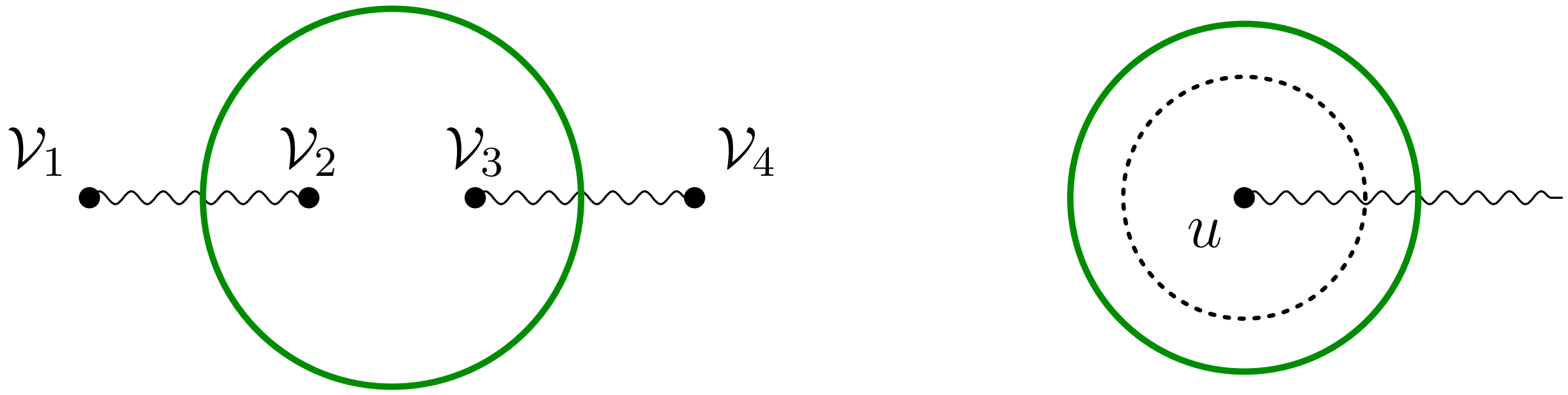
\begin{figure}[t]
    \centering

    \begin{minipage}[t]{0.48\textwidth}
        \centering
        \resizebox{\linewidth}{!}{%
        \begin{tikzpicture}[
            line cap=round,
            line join=round,
            branch cut/.style={
                thin,
                decorate,
                decoration={
                    snake,
                    amplitude=1.2pt,
                    segment length=6pt
                }
            }
        ]
            \path[use as bounding box]
                (-2.6,-2.15) rectangle (2.6,2.15);

            \draw[branch cut] (-2.0,0) -- (-0.55,0);
            \draw[branch cut] (0.55,0) -- (2.0,0);

            \draw[green!55!black, very thick]
                (0,0) circle (1.25);

            \fill (-2.0,0) circle (2pt)
                node[above left] {\small $\mathcal{V}_1$};
            \fill (-0.55,0) circle (2pt)
                node[above] {\small $\mathcal{V}_2$};
            \fill (0.55,0) circle (2pt)
                node[above] {\small $\mathcal{V}_3$};
            \fill (2.0,0) circle (2pt)
                node[above right] {\small $\mathcal{V}_4$};

            \node at (0,-1.85) {};
        \end{tikzpicture}%
        }
    \end{minipage}
    \hfill
    \begin{minipage}[t]{0.48\textwidth}
        \centering
        \resizebox{\linewidth}{!}{%
        \begin{tikzpicture}[
            line cap=round,
            line join=round,
            branch cut/.style={
                thin,
                decorate,
                decoration={
                    snake,
                    amplitude=1.2pt,
                    segment length=6pt
                }
            }
        ]
            \path[use as bounding box]
                (-2.6,-2.15) rectangle (2.6,2.15);

            \draw[branch cut] (0,0) -- (2.1,0);

            \draw[thick, dotted] (0,0) circle (0.8);
            \draw[green!55!black, very thick]
                (0,0) circle (1.15);

            \fill (0,0) circle (2pt);
            \node[below left] at (0,0) {$u$};

            \node at (0,-1.85) {};
        \end{tikzpicture}%
        }
    \end{minipage}

    \caption{Multi-cover geometries for the Gross--Mende saddle (left) and the disk amplitudes (right). Wavy lines denote branch cuts, $\mathcal{V}_i$'s denote vertex operator insertions, while the dotted circle indicates the location of the boundary. Green circles show how the worldsheet is cut. For the Gross–Mende saddle, it lifts to multiple disconnected circles, whereas for the disk amplitudes it lifts to a single circle that winds multiple times around the boundary.
    }
    \label{fig:gross-mende-cutting-contours}
    \vspace{1.5em}
\end{figure}

It would be interesting to test our expectations for the subleading Reggeons directly in higher genus amplitudes, e.g. $(g,b,n) = (1,1,2)$.

\subsection{Relation to sister trajectories}\label{subsec:sister}
While our subleading Reggeon saddles resemble, and share the same Regge slope as, the saddles of Gross and Mende \cite{Gross:1987kza,Gross:1987ar},\footnote{See also \cite{Banerjee:2024ibt} for Regge limit of closed string scattering at genus one.} they differ in an important way in the Regge limit. In our $l$-th subleading Reggeon saddle, a worldsheet boundary winds $l$ times around the corresponding boundary (of the disk centered at $u$) on the base sphere. This corresponds on the curve, e.g.\ \eqref{eq: l3 cover} and \eqref{eq: l2 cover}, to cutting along a trajectory traced out when encircling the branch point $u$ $l$-times. We can contrast this with Gross-Mende saddles describing the high energy, fixed angle scattering of closed strings. If we ``cut'' an $l$-cover Gross-Mende solution across a long tube that forms in their Regge limit, we would find $l$ boundaries on each surface after the cut, as opposed to one boundary winding $l$-times, see Figure \ref{fig:gross-mende-cutting-contours}. Physically,
this reflects the fact that the Regge limit of higher-genus four-point
amplitudes is controlled by the exchange of multiple Pomerons rather
than a single subleading Reggeon. The distinction is also reflected in
the intercept: the intercept obtained in \cite{Banerjee_2025} does not
agree with the subleading Reggeon intercept in \eqref{eq:alphaeff}.

\begin{figure}[t]
    \centering
    \begin{tikzpicture}[
        line cap=round,
        line join=round,
        branch cut/.style={
            thin,
            decorate,
            decoration={
                snake,
                amplitude=1.2pt,
                segment length=6pt
            }
        }
    ]
        \draw[branch cut] (-1.0,0) -- (1.0,0);

        \draw[green!55!black, very thick]
            (-1.8,0) circle (1.3);

        \fill (-1.0,0) circle (2pt)
            node[above] {$\mathcal{V}_4$};
        \fill (1.0,0) circle (2pt)
            node[above] {$\mathcal{V}_3$};

        \fill (-2.55,0) circle (2pt)
            node[above] {$\mathcal{V}_{5,6}$};
        \fill (2.55,0) circle (2pt)
            node[above] {$\mathcal{V}_{1,2}$};
    \end{tikzpicture}
    \vspace{0.5em}

    \caption{An example of a double-cover for the six-point amplitude that would lead to a single subleading Reggeon exchange. The vertex operators $\mathcal{V}_{3,4}$ are placed at the branch points while $\mathcal{V}_{1,2}$ and $\mathcal{V}_{5,6}$ are on different sheets.}
    \label{fig:higher-point-cutting-contour}
    \vspace{1.5em}
\end{figure}
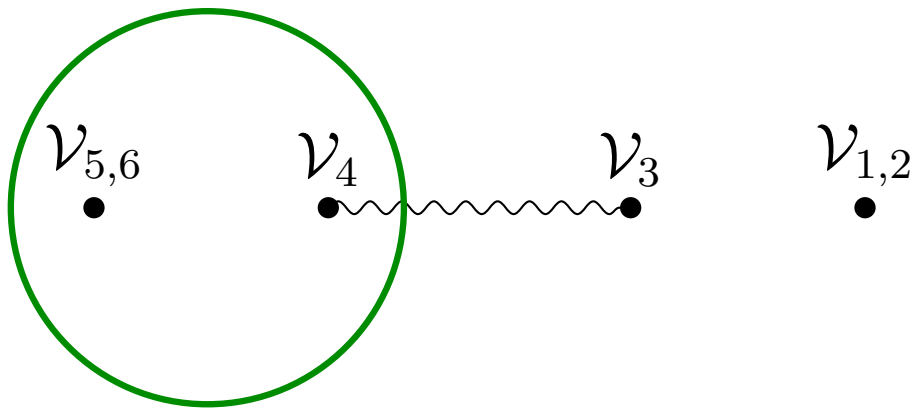

For higher-point closed-string amplitudes, by contrast, multi-covering
geometries can admit a cutting contour that lifts to a single connected
circle; see Figure~\ref{fig:higher-point-cutting-contour} for an example. This suggests
that there may be a kinematic limit in which the leading behavior of
higher-point amplitudes is controlled by subleading stringy Reggeons.
Indeed, higher-point amplitudes in multi-Regge kinematics have been found
to be governed by the so-called ``higher sister'' trajectories
\cite{Barratt:1977qb,Hoyer:1976xj,Hoyer:1976xw,Hoyer:1976ur,Carbon:1994nz,Carbon:1995az,Quiros:1978ds},
whose slopes and intercepts match precisely those in \eqref{eq:alphaeff}. It would
be interesting to identify the classical saddle responsible for the
multi-Regge limit and use it to test this proposed connection.

\section*{Acknowledgments} 

We thank Monica Guica and Martin Schnabl for helpful discussions. 

The work of the group at ETH (CC and JHL) is supported by the Simons Foundation grant 994306 (Simons Collaboration on Confinement and QCD Strings) and by the NCCR SwissMAP funded by the Swiss National Science Foundation. The authors used ChatGPT and Claude to assist with manuscript revisions. The computations were performed by the authors.

\appendix
\section{Details on the large boost expansion}
\label{Further developments for the Sommerfeld-Watson transform of the annulus amplitude}

\subsection{Explicit checks of the alternative residue formula}

Let us give an explicit demonstration of the statement \eqref{statement to get PN} for low values of $N$. We compute the coefficients $ c_N$, defined as 
\begin{equation}
      q^{-2}\prod_{k=1}^\infty \left( \frac{1}{1-q^{2k}}\right)^{22}\frac{1}{1-zq^{2k}}\frac{1}{1-z^{-1}q^{2k}} = \sum_{N} c_N q^{N},
\end{equation}
directly from the $q$-expansion of the amplitude by introducing a cut-off $K$ for the products over $k$. These are given by 
\ie
    c_{-2} &= 1 \\
    c_{0} &= z + \frac{1}{z} + 22  \\
    c_{2} &= z^2 + \frac{1}{z^2} + 23z + \frac{23}{z}+ 276 \\
    c_{4} &= z^3 + \frac{1}{z^3} +  23z^2 + \frac{23}{z^2}+ 299z + \frac{299}{z} + 2554 \\
    c_{6} &= z^4 + \frac{1}{z^4} + 23z^3 + \frac{23}{z^3}+ 300 z^2 + \frac{300}{z^2} + 2852z + \frac{2852}{z} +19298   \\
    c_{N} &= 0 \quad \text{for }N < -1, \dots  \text{ and } N \text{ odd}.
\fe
We can compare these coefficients with \eqref{PN(z)}, with the same cut-off $K$ for the products and a cut-off for the sum over $l$ at $L=K$ for the residues considered. We have
\ie
    P_{-2}(z) &= 1 + O\!\left( \frac{1}{z^{21/5}}\right)  \\
    P_{0}(z) &= z  + 22 + \frac{1}{z}+O\!\left( \frac{1}{z^{21/5}}\right)   \\
    P_{2}(z) &= z^2 + 23z + 276 + \frac{23}{z}+\frac{1}{z^2} + O\!\left( \frac{1}{z^{13/3}}\right)  \\
    P_{4}(z) &= z^3 + 23z^2 + 299z +2554  + \frac{299}{z}+ \frac{23}{z^2} + \frac{1}{z^3}+ O\!\left( \frac{1}{z^{17/4}}\right) \\
     P_{6}(z) &= z^4  + 23z^3  + 300z^2  + 2852z  + 19298  + \frac{2852}{z}+ \frac{300}{z^2} + \frac{23}{z^3}+ \frac{1}{z^4} +O\!\left( \frac{1}{z^{17/4}}\right) \\
     P_{i}(z) &= 0  \quad \text{for }i = -3,-4, -5, \cdots  \text{ or  for } i \text{ odd}.
\fe
This shows that the two expressions coincide up to the order $O\!\left( \frac{1}{z^{\#}}\right)$ that we have explicitly checked. The expressions in fact remain equivalent to all orders in the expansion in $z^{-1}$ (see Section 7.2 of \cite{Lee:2025veh}).

\subsection{Momentum integral term by term}

The first term in $P_N(z)$, $l=1$, is given by 
\begin{align}
    P_N^{(l=1)}(z) =\frac{1}{2} z^{(N+2)/2}\Big( e^{i\pi (N+2)} g_{1,-1} + g_{1,0} \Big) ,
\end{align}
where we have introduced $g_{l,n}$ as a shorthand for the oscillator terms in $P_{N}(z)$, 
\begin{equation}
    g_{l,n} = \left(\frac{1}{1-z^{-1}}\right)^{22} \frac{1}{1-z^{-2}} \prod_{\substack{k=1 \\ k \neq l}}^\infty \left(\frac{1}{1-z^{-k/l}e^{2 \pi i nk/l}}\right)^{22} \frac{1}{1-z^{-1-k/l}e^{2 \pi i nk/l}}\frac{1}{1-z^{1-k/l}e^{2 \pi i nk/l}}.
\end{equation}
For $l=1$, we have $ g_{1,-1}=g_{1,0}$, hence the integral we want to compute is given by 
\begin{equation}
   -   \frac{1}{\as}\frac{V_{p}}{\sinh \eta} \int_{-\infty}^\infty \frac{d^{d_\perp}p}{(2 \pi )^{d_\perp}} e^{i p \cdot x} \frac{1}{2}z^{(N+2)/2} \frac{e^{i \pi N}+1}{\sin (N \pi)}g_{1,0} \Big|_{N= - \frac{\as p^2}{2}+ i \varepsilon}.
   \label{Integral for l=1}
\end{equation}
At this point, the $i\varepsilon$-prescription becomes important. Indeed, we can write
\begin{equation}
    \frac{e^{i \pi N}+1}{\sin (N \pi)}\Big|_{N= - \frac{\as p^2}{2}+ i \varepsilon} = -2i \frac{e^{i\pi N}}{1-e^{i\pi N}}\Big|_{N= - \frac{\as p^2}{2}+ i \varepsilon} = -2i \sum_{n=0} e^{-\frac{i\as p^2\pi (n+1)}{2}},
    \label{Geometric series expression for l=1}
\end{equation}
where in the last step, the factor $e^{-\varepsilon \pi}$ allowed us to expand as a geometric series. Substituting into \eqref{Integral for l=1}, the integral becomes a Gaussian integral that we can easily solve and get
\begin{equation}
     -   \frac{1}{\as}\frac{V_{p}}{\sinh \eta} \frac{1}{(4 \pi)^{d_\perp/2}}\left[ -i e^{2 \eta } \sum_{n=0}\left( \frac{2 \as^{-1}}{\eta + i \pi ( n+1)} \right)^{d_\perp /2}  e^{- \frac{x^2}{2\as(\eta + i \pi ( n+1))}}\right ] g_{1,0}.
\end{equation}
We proceed by focusing on the $l=2$ term of $P_N(z)$. The sum over $n$ in \eqref{PN(z)} gives four terms, which, similarly to the $l=1$ case, can be reduced to two. Indeed,  $g_{2, -2}= g_{2, 0}$ and $g_{2,-1}= g_{2,1}$, and the
$P_N^{(l=2)}(z)$ is given by 
\begin{align}
P_N^{(l=2)}(z) =
    &\frac14 z^{(N+2)/4} \Big( e^{i\pi (N+2)} +1  \Big)g_{2,0} +
    \frac14 z^{(N+2)/4} 2 \cos \left( \frac{N+2}{2} \pi  \right) g_{2,1}.
    \label{Two terms for l=2}
\end{align}
For the first piece, we can apply \eqref{Geometric series expression for l=1} and solve the Gaussian integral, which gives
\begin{equation}
    -   \frac{1}{\as}\frac{V_{p}}{\sinh \eta} \frac{1}{(4 \pi)^{d_\perp/2}}\left[ -\frac{i}{2} e^\eta \sum_{n=0}\left( \frac{4\as^{-1}}{\eta + i \pi ( 2n+2)} \right)^{d_\perp /2}  e^{- \frac{x^2}{\as(\eta + i \pi ( 2n+2))}} \right ] g_{2,0}.
\end{equation}
For the second term in \eqref{Two terms for l=2}, notice that 
\begin{equation}
    \frac{2 \cos \left( \frac{N+2}{2} \pi  \right)}{\sin(N\pi)} \Big|_{N= - \frac{\as p^2}{2}+ i \varepsilon} = 2i \sum_{n=0} e^{-\frac{i \as p^2\pi}{4}(2n+1)}.
    \label{geometric series for the cos}
\end{equation}
Hence, again, we should perform a Gaussian integral, which gives
\begin{equation}
    -   \frac{1}{\as}\frac{V_{p}}{\sinh \eta} \frac{1}{(4 \pi)^{d_\perp/2}}\left[ \frac{i}{2} e^\eta \sum_{n=0}\left( \frac{4\as^{-1}}{\eta + i \pi ( 2n+1)} \right)^{d_\perp /2}  e^{- \frac{x^2}{\as(\eta + i \pi ( 2n+1))}} \right ] g_{2,1}.
\end{equation}
Finally, we also show the $l=3$ terms of $P_N(z)$ since it is less trivial than the first two terms. In this case, the sum over $n$ in \eqref{PN(z)} gives six terms, which can be reduced to three
\begin{equation}
    g_{3,-3}= g_{3,0}, \quad g_{3,-2} = g_{3,1}, \quad g_{3,-1} = g_{3,2},
\end{equation}
since $e^{\mp 4\pi i k/3} = e^{\pm2\pi i k/3}$. Then, $P_N^{(l=3)}(z)$ is given by
\begin{multline}
    P_N^{(l=3)}(z) = \frac16 z^{\frac{(N+2)}{6}} \left( e^{i\pi N} + 1 \right) g_{3,0}\, + \frac16 z^{\frac{(N+2)}{6}} 2e^{\frac{i \pi }{6}(N+2)} \cos \left(\frac{\pi (N+2) }{2} \right)  g_{3,-2} \,+ \\ +\frac16 z^{\frac{(N+2)}{6}} 2e^{-\frac{i \pi }{6}(N+2)} \cos \left(\frac{\pi (N+2) }{2} \right)  g_{3,-1}.
\end{multline}
For the first term, as above, we can apply \eqref{Geometric series expression for l=1}, and obtain
\begin{equation}
      -   \frac{1}{\as}\frac{V_{p}}{\sinh \eta} \frac{1}{(4 \pi)^{d_\perp/2}}\left[ -\frac{i}{3} e^{\frac23\eta} \sum_{n=0}\left( \frac{6\as^{-1}}{\eta + i \pi ( 3n+3)} \right)^{d_\perp /2}  e^{- \frac{6x^2}{4\as(\eta + i \pi ( 3n+3))}} \right ]g_{3,0}.
\end{equation}
For the second and third terms, instead, we use \eqref{geometric series for the cos}, and we get, respectively, 
\begin{multline}
     - \frac{1}{\as}\frac{V_{p}}{\sinh \eta} \frac{i}{3} e^{\frac{i \pi}{3}} e^{\frac23 \eta} \int_{-\infty}^\infty \frac{d^{d_\perp}p}{(2 \pi )^{d_\perp}} e^{i p \cdot x}  \sum_{n=0} e^{-\frac{\as p^2 }{6}\left( \eta  + i\pi (3n +2)\right) }\\ = - \frac{1}{\as}\frac{V_{p}}{\sinh \eta} \frac{1}{(4 \pi)^{d_\perp/2}}\left[ \frac{i}{3}  e^{\frac23 \eta} e^{\frac{i \pi}{3}}\sum_{n=0}\left( \frac{6\as^{-1}}{\eta + i \pi ( 3n+2)} \right)^{d_\perp /2}  e^{- \frac{6x^2}{4\as(\eta + i \pi ( 3n+2))}} \right ]g_{3,-2},
\end{multline}
and 
\begin{multline}
     - \frac{1}{\as}\frac{V_{p}}{\sinh \eta} \frac{i}{3} e^{-\frac{i \pi}{3}} e^{\frac23 \eta} \int_{-\infty}^\infty \frac{d^{d_\perp}p}{(2 \pi )^{d_\perp}} e^{i p \cdot x}  \sum_{n=0} e^{-\frac{\as p^2 }{6}\left( \eta  + i\pi (3n +1)\right) }\\ = - \frac{1}{\as}\frac{V_{p}}{\sinh \eta} \frac{1}{(4 \pi)^{d_\perp/2}}\left[ \frac{i}{3}  e^{\frac23 \eta} e^{-\frac{i \pi}{3}}\sum_{n=0}\left( \frac{6\as^{-1}}{\eta + i \pi ( 3n+1)} \right)^{d_\perp /2}  e^{- \frac{6x^2}{4\as(\eta + i \pi ( 3n+1))}} \right ]g_{3,-1}.
\end{multline}
The argument can be repeated for all $l$ terms in \eqref{PN(z)}. Then, using the $i\varepsilon$-prescription, each of the remaining terms can be written as a Gaussian integral, which can be easily computed.

\bibliography{references}

\bibliographystyle{utphys}

\end{document}